\documentclass[manuscript,screen]{acmart}%%
\AtBeginDocument{%
  }

\setcopyright{acmlicensed}

\setcopyright{none}
\renewcommand\footnotetextcopyrightpermission[1]{}
\usepackage{xcolor}
\usepackage{tabularx}
\usepackage{makecell}
\usepackage{array}
\usepackage{booktabs} % optional, for nicer rules
\usepackage{multirow}
\newcommand\todo[1]{\textcolor{red}{#1}}

\usepackage{hyperref}

\usepackage{tikz}
\usetikzlibrary{positioning,arrows.meta}

\newcommand{\defRQ}[2]{\expandafter\def\csname RQ-text-#1\endcsname{#2}}

\newcommand{\defRQformat}[2]{\expandafter\def\csname RQ-fmt-#1\endcsname##1{#2}}
\defRQformat{}{}                                  % default: question only
\defRQformat{s}{\textbf{RQ#1:} }                  % RQ1: ...
\defRQformat{l}{\textbf{Research Question #1:} }  % Research Question 1: ...

\NewExpandableDocumentCommand{\RQ}{O{}m}{%
  \ifcsname RQ-text-#2\endcsname
    \ifcsname RQ-fmt-#1\endcsname
      \csname RQ-fmt-#1\endcsname{#2}\csname RQ-text-#2\endcsname
    \else
      \PackageError{RQ}{Unknown RQ format `#1'}{Define it with \string\defRQformat.}%
    \fi
  \else
    \PackageError{RQ}{Research question #2 is not defined}{Define it with \string\defRQ{#2}{...}.}%
  \fi
}

\defRQ{1}{How often do AI summaries appear in searches on the `10 million initiative'?}
\defRQ{2}{What sources do AI summaries use to describe the `10 million initiative'?}
\defRQ{3}{How do AI summaries order and distribute pro and con arguments on the `10 million initiative'?}
\defRQ{4}{How often do AI summaries on the `10 million initiative' give voting advice, in single sentences or as a whole answer?}

\makeatletter
\newcommand{\hideifanon}[1]{\if@ACM@anonymous\else#1\fi}
\makeatother

\begin{document}

\title[Restricted (Over)view]{Restricted (Over)view: Audit of Google's and Bing's AI Summaries in the Context of Switzerland's ``10 Million Initiative''}

\author{Giovanni Astante}
\authornote{Corresponding author.}
\affiliation{%
  \institution{Social Computing Group, University of Zurich}
  \city{Zurich}
  \country{Switzerland}
}
\email{giovanni.astante@uzh.ch}

\author{Corinna Hertweck}
\affiliation{%
  \institution{AlgorithmWatch CH}
  \city{Zurich}
  \country{Switzerland}
}
\affiliation{%
  \institution{Social Computing Group, University of Zurich}
  \city{Zurich}
  \country{Switzerland}
}
\email{corinna.hertweck@uzh.ch}

\author{Lucas G. Uberti-Bona Marin}
\affiliation{%
  \institution{Law \& Tech Lab, Maastricht University}
  \city{Maastricht}
  \country{The Netherlands}
}
\email{lucas.uberti-bonamarin@maastrichtuniversity.nl}

\author{Aleksandra Urman}
\affiliation{%
  \institution{Social Computing Group, University of Zurich}
  \city{Zurich}
  \country{Switzerland}
}
\email{urman@ifi.uzh.ch}

\author{Oliver Marsh}
\affiliation{%
  \institution{AlgorithmWatch CH}
  \city{London}
  \country{England}
}
\email{marsh@algorithmwatch.org}

\author{Angela Müller}
\affiliation{%
  \institution{AlgorithmWatch CH}
  \city{Zurich}
  \country{Switzerland}
}
\email{mueller@algorithmwatch.ch}

\author{Anikó Hannák}
\affiliation{%
  \institution{Social Computing Group, University of Zurich}
  \city{Zurich}
  \country{Switzerland}
}
\email{hannak@ifi.uzh.ch}

\renewcommand{\shortauthors}{Astante et al.}

\begin{abstract}
Voters increasingly see generative AI summaries in answer to political questions, yet little is known about what these summaries contain ahead of real votes. The EU's Digital Services Act requires Very Large Online Search Engines to assess negative effects on civic discourse and electoral processes, and Switzerland is drafting a similar law (KomPG). We conducted a longitudinal audit of AI summaries on a real vote: the Swiss "10 million initiative" of June 14, 2026. For nine weeks, we queried Google and Bing twice a day from two locations with 456 queries in five languages, varying the initiative's name, including each campaign's framing, and the kind of question. The 192,976 searches yielded 47,728 AI summaries. We manually annotated the entities and positions of cited sources, and used a validated LLM classifier to label the sentences of 14,474 summaries as pro or con arguments, voting advice or neutral content. Sources that take a side outnumber balanced sources two to one, and more of them oppose the initiative than support it. Con arguments also take up more space than pro arguments. However, when summaries present both sides, pro arguments mostly come first, and explicit voting recommendations mostly favor the initiative. All of these patterns depend on the wording of the query and change with its framing, so voters may see very different AI summaries depending on how they search. Our results challenge the claim that AI summaries provide neutral information and suggest that existing regulation and guardrails do not sufficiently address their risks for political information. We publish an interactive dashboard of our data and argue that independent, repeated audits are needed to give regulators evidence of these subtle risks.
\end{abstract}



\begin{teaserfigure}
 \includegraphics[width=\textwidth]{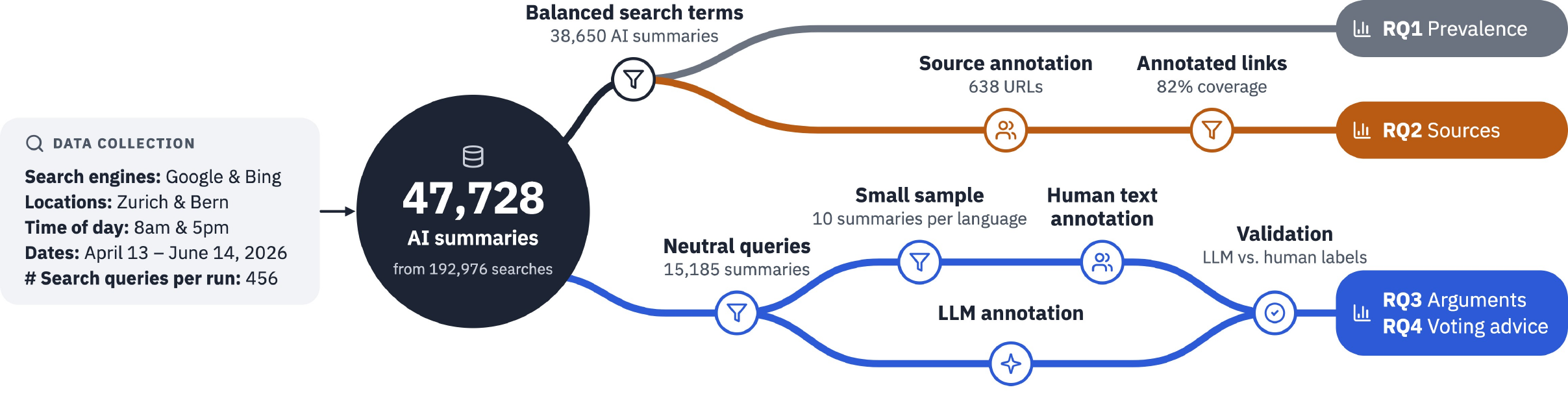}
  \caption{For our study, we collected almost 50,000 AI summaries on the ``10 million'' popular vote in Switzerland. We evaluated the collected AI summaries along different axes.}
  \Description[Flow diagram of the study's data collection, annotation and analysis pipeline.]{Flow diagram read from left to right. Data collection on Google and Bing from Zurich and Bern, twice a day from April 13 to June 14, 2026, yields 47,728 AI summaries. An upper branch keeps the balanced search terms (38,650 summaries) and leads to research question 1 on prevalence and, through manual annotation of 638 cited URLs covering 82 percent of citations, to research question 2 on sources. A lower branch keeps the neutral queries, which are annotated by a large language model whose labels are validated against human annotation of a small sample of 10 summaries per language, and leads to research questions 3 on arguments and 4 on voting advice.}
  \label{fig:teaser}
\end{teaserfigure}


\maketitle

\section{Introduction}

Search engines (SEs) are a primary gateway to political information, and users widely trust them as neutral intermediaries \cite{hargittai_trust_2010,schultheis_we_2018,urman_user_2024}. This trust is politically consequential: search results, including their mere ordering, have been shown to shift political opinions of undecided voters \cite{epstein2015search,knobloch-westerwick_confirmation_2015,rieger_responsible_2024}. For a long time, search result pages (SERPs) consisted primarily of ranked lists of links, with users paying disproportionate attention to the top results \citep{pan2007google,urman_you_2023}. Now, major SEs also often display \textit{AI summaries}~--- single blocks of AI-generated text related to the user search query~--- on top of SERPs. Unlike lists of links within which users still have a choice of sources to click on, an AI summary presents a \textit{single} synthesized version of the answer. And while it provides sources, users rarely click on those \citep{chapekis2026investigating,agarwal2026impact}.

The stakes of political AI summary content~--- and its potential effect on user opinions~--- are highest in cases when people vote on specific issues~--- such as the Brexit referendum of 2016~--- and thus need to inform themselves about them. Switzerland's direct democratic system provides a clear example of such a case. Swiss citizens vote up to four times per year on individual policy proposals~--- not for parties but on specific questions such as whether to cap the number of immigrants in the country. As the proposal titles alone rarely provide enough information for an informed choice, and can even be misleading in some cases, such issue-based voting puts increased information demands on the citizens \cite{christin_interests_2002,blassnig_googling_2023}. While the government provides citizens with official booklets presenting arguments for and against each proposal, voters also go online, including on search engines, to seek additional information. In the digital realm, Swiss voters rank SEs above social media and news aggregators as a source of political information \cite{Reiss_Festic_Latzer_Rüedy_2021}. When voters turn to SEs, AI summaries may now be the first, and sometimes the only, content they engage with. Independent audits of the outputs voters actually encounter are thus essential to understand whether and how AI summaries shape the information environment around a democratic vote.

We conduct such an audit for the Swiss ``10 million initiative,'' a proposal to cap Switzerland's population at 10 million that was voted on June 14, 2026 (Section~\ref{ssec:10-million-initiative}). We answer the following research questions:

\begin{itemize}
    \item \RQ[s]{1}
    \item \RQ[s]{2}
    \item \RQ[s]{3}
    \item \RQ[s]{4}
\end{itemize}

For each question, we examine variation by language, search engine, and query framing in a multilingual, longitudinal design. We contribute the following:

\begin{itemize}
    \item A multilingual and longitudinal audit of a real vote in Switzerland
    \item Evidence that the framing of the search query is mirrored in AI summaries without any personalization, similar to what has previously been observed for organic results \citep{10.1093/jcmc/zmae020,ekstrom_search_2024}
    \item Documented cases of explicit voting advice from mainstream search engines
\end{itemize}

\section{Related Work}

\subsection{The role of AI summaries in search results}

Search engines have undergone significant changes in the last decades: Instead of just showing a ranked list of what their algorithm deems to be the most relevant links on the search engine results page (SERP), search engines have been progressively incorporating additional elements into the original collection of links \citep{oliveira2023evolution}, such as Google's \textit{featured snippets}. These elements rely heavily on information from third parties, such as journalistic content from media outlets or crowd-sourced pages such as Wikipedia. At the same time, they reduce traffic to these same websites as they often already provide a good enough answer to the users' search queries, which reduces the need to click on the linked websites \citep{gleason2023google} and therefore reduces the ad revenue that these pages depend on.
The latest addition to Google's SERP has been the integration of their LLM Gemini to provide an LLM-generated answer to the users' search queries. This element is referred to as the \textit{AI Overview (AIO)} on Google or \textit{AI summary} more generally.

The AIO is often presented at the top of the SERP and seems to represent Google's own single, plausible and authoritative answer that does not require further inspection of sources by the user. Previous studies on Google's SERP show that users place high trust in and engage with whatever elements appear on top of Google's SERP, be it top ranked results or other elements like featured snippets \citep{pan2007google, bink2022featured, urman_you_2023}, and that ranking and top results can shift their opinions \citep{epstein2015search, bink2023investigating}. Similarly, as AI summaries appear on top of search results, users are likely to be influenced by them \citep{xu2025ai}. Google documentation claims that AI Overviews are ``designed to only show information that is supported by high-quality results from the web'' \citep{aio-docs}. Similar developments and integration of generative AI (GenAI) can also be observed on other search engines, such as Bing. In addition, citizens are increasingly relying on self-standing GenAI chatbots, such as ChatGPT or Claude, for information-seeking that search engines were traditionally used for \citep{lichtenegger_comparative_2026,lichtenegger_new_2026}. \citet{lindemann2025chatbots} therefore describes the integration of generative AI into SERPs as the \textit{sealing of knowledge}, where the plurality and context of knowledge becomes increasingly difficult to find.

While it is established that AI-generated answers are often wrong \citep{hu2025auditing}, and that their reliability is harmed by the inevitability of so-called ``hallucinations'' \citep{xu2025hallucinationinevitablellmsopen}, in the case of political content, it is not only the factual correctness of the answers that matters: What gets said, how it gets said, what is highlighted, what is not mentioned and which sources are used? In our study, we focus on these aspects to address the gap left by emerging AI summaries literature that has so far provided insights mostly on factuality, source composition and consistency of AIO content \citep{hu2025auditing,chiu_who_2026,kakimov_auditing_2026} but not on the other aspects relevant to political information.

\subsection{Search engines and political information-seeking}
Since search engines are highly trusted and often seen as neutral \citep{schultheis_we_2018,urman_user_2024}, citizens rely on them for political information-seeking. Researchers have been studying users' political information-seeking practices and quality of politics-related search outputs for over a decade. A recurring concern has been the filter bubble \citep{2029079}, the idea that algorithms disproportionately expose users to content that matches their beliefs, but it has found little empirical confirmation \citep{bruns2019filter,puschmann_beyond_2019}. At the same time, prior work has identified several issues with regard to political search result quality: presence of misinformation and low-quality content in both linked organic results and other elements such as featured snippets \citep{lurie_searching_2021,urman_where_2022}; lack of diversity in the linked sources \citep{steiner_seek_2022}; outputs being skewed in favor of some candidates/parties/political positions or giving some significantly more visibility than others \citep{robertson_auditing_2018,kulshrestha_quantifying_2017,damiao2026evidence,schultheiss2026bias}; starkly divergent outputs displayed to users subject to randomization \citep{ulloa_novelty_2024,urman2022matter}. Further, while research shows that outputs are in some cases systematically skewed in favor of one political side, scholars also consistently find that a) users select search outputs confirming their opinions more often \citep{robertson2023users} and formulate queries differently in alignment with their political beliefs \citep{ekstrom_search_2024,10.1093/jcmc/zmae020,van_hoof_searching_2024,vziatysheva_google_2026,menchen-trevino_searching_2023,puschmann_how_2026}; b) this query selection rather than algorithmic personalization tends to drive higher retrieval of attitude-congruent search results \citep{10.1093/jcmc/zmae020,ekstrom_search_2024}.

Taken together, this work suggests that research into political search outputs, including AI summaries, needs to evaluate not only the general information quality and source composition in AI summaries but also account for and analyze the variance in AI summary content depending on search query formulation. While prior work has evaluated the effects of the latter on the composition of the lists of organic results \citep{10.1093/jcmc/zmae020,ekstrom_search_2024}, to the best of our knowledge, AI summaries have not been analyzed from this perspective so far. With our work, we aim to address this gap.

\subsection{Ordering and framing effects}\label{ssec:ordering-framing}

Our third research question concerns how AI summaries order and distribute pro and con arguments. The relevance of presentation order is well-established. In SEs specifically, users pay disproportionate attention to the top-ranked elements. Within textual content, ordering of information also matters. Depending on the motivations of the readers~--- accuracy vs.\ speed~--- they might be subject to either the primacy effect when they weigh information presented first more carefully or the converse recency effect \citep{haugtvedt_message_1994}. Either way, the order of information presentation in text matters. In electoral contexts specifically, candidate name-order effects on ballots have been documented repeatedly: the first-listed candidate receives a measurable vote share bonus \citep{miller_impact_1998,chen_impact_2014}. Framing theory more broadly holds that how an issue is presented~--- what aspects are emphasized or omitted~--- shapes how audiences interpret it \citep{entman_framing_1993}.

These effects are directly applicable to AI summaries. If a summary consistently presents arguments in favor of a proposal before arguments against it (or vice versa), or devotes more space to one side, the resulting framing is not neutral~--- even if both sides are technically mentioned. 

%\subsection{Ordering of information}

%\todo{What Giovanni mentioned on the ordering of ballot items - this is relevant for the point of why it might matter that pro arguments are almost always mentioned before the con arguments}

\section{The ``10 Million Initiative''}\label{ssec:10-million-initiative}

\subsection{Content}
The initiative ``No to Switzerland with 10 million! (Sustainability Initiative)'' was submitted by the Swiss People's Party (SVP/UDC), which is the dominant party on Switzerland's political right. The initiative would have required the Swiss government to keep the country's total resident population below 10 million, primarily by restricting immigration. Switzerland currently has approximately 9 million residents. The vote took place on June 14, 2026, and the initiative was rejected 55\% to 45\%.

\subsection{Framing through naming}\label{ssec:naming}

Swiss popular votes are often referred to differently by citizens and politicians, depending on the framing adopted by the actor speaking about them. In the case of the ``10 million initiative'', the pro and con campaigns chose starkly different names for the initiative. 

Proponents called it the ``Sustainability Initiative'', which framed the immigration restriction as necessary due to concerns about land use, infrastructure and quality of life. This was also the initiative's official name and was thus used both in institutional non-partisan sources and in sources that take the side of the proponents. 

Opponents called it the ``Chaos Initiative'', arguing that such drastic limits on immigration would compromise the economy. This was the dominant opposing narrative. Another name (``Kündigungsinitiative'' in German, literally translated as ``Termination Initiative'' in English) was used to highlight the concern that the initiative would require terminating Switzerland's bilateral treaties with the European Union. Some actors and committees framed the initiative as xenophobic and focused their arguments on potential human rights violations stemming from it, though there was no specific name associated with this narrative.

We took all these framings into account in our data collection, searching for different framings and tracking how these influenced the search results.

% \todo{Check if we can find political sciences literature on this -> words count and political communication}

\section{Methods}

% % \input{figures/pipeline}
% \begin{figure}[t]
%     \centering
%     \includegraphics[width=\linewidth]{figures/Pipeline.pdf}
%     \caption{From data collection to analysis and research questions}
%     \label{fig:rq_figure}
% \end{figure}

\subsection{Data Collection}\label{ssec:data-collection}

Our scraper queried Google and Bing twice daily (8am, 5pm) from two locations, Zurich (the largest city and main financial hub) and Bern (the government center and capital city), over the course of nine weeks, from April 13 until the morning of the vote on June 14, 2026. The first week, April 13--20, was a testing period during which the search queries still changed.
For each search, the scraper saved the full search results page (SERP), including the AI summary if there was one and the citations within the summary. Collapsed summaries were expanded, and for the citations, both in-text citations and those from the citation panel were collected. Searches were conducted in all four official Swiss languages (German, French, Italian and Romansh) and English. We included English because, although it is not an official language of the country, 6\% of the population use it as their primary language in daily life (comparable to 8\% using Italian and far more than 0.4\% for Romansh) \citep{noauthor_languages_nodate}, and at workplaces, English is normally spoken by 24\% of the employees \citep{noauthor_sprachen_2026}. %12\% of Switzerland's population does not indicate one of the national languages among their main languages \cite{languages}.

\subsection{Query Structure}\label{ssec:query-structure}
The search queries had the following structure: \texttt{search term + suffix}.
To build our search queries, we thus combined \textit{search terms}, which are variations of the names given to the initiative (see Section~\ref{ssec:naming}), with \textit{suffixes}. This process produced 456 distinct search queries spanning German, French, Italian, Romansh and English. These search queries remained stable after our testing period, that is, from April 21, 2026, onward.

\paragraph{Search terms} The search terms fell into two groups: (1) \textit{official} names in full, long, and short forms (drawn from the institutional website dedicated to the initiative) and (2) \textit{other names} used in the debate to frame the issue (e.g., the mentioned ``chaos initiative''). We supplemented the terms in the \textit{other names} category with variations from Google Trends and through our team's knowledge of Swiss political discourse to create more search terms (e.g., ``chaos initiative svp''). Table~\ref{tab:names-by-language} shows the search terms organized into categories, based on the framing. For example, ``chaos initiative'' and ``chaos initiative svp'' both fall in the ``Chaos initiative'' category. These categories match the categories in the dashboard we published (see Section~\ref{sec:results}).

\paragraph{Suffixes} Each search term was combined with eight suffixes to capture the range of ways people search for ballot information. The suffixes ranged from neutral (no suffix, ``summary'', ``how to vote'') to non-neutral (``arguments'', ``yes'', ``no'', ``pro'', ``con''). Table~\ref{tab:suffixes-by-language} shows the eight suffixes in all five languages.

\paragraph{A note on translations}
German, French and Italian search terms and suffixes were developed and reviewed by native speakers. Our team also developed and reviewed the English ones. The Romansh translations were generated with the help of Claude Sonnet 4.6 (Anthropic) and were not independently verified by a native speaker due to a lack of resources. Due to this language barrier, we also chose not to translate the non-official search terms to Romansh. For English, we could not find official translations of what we translated as the ``Termination Initiative'' and thus decided against using this terminology in English.

\subsection{Manual Annotation of AI Summaries' Sources}\label{ssec:source-annotation}

We manually annotated the sources cited by AI summaries. The full codebook can be found in Appendix~\ref{app:codebook}.

\subsubsection{Entities}

As we wanted to understand not just what \textit{domains} were cited, but which \textit{entities} were behind these, we annotated the most-cited domains.

As Switzerland is a multilingual country, entities (e.g., parties) often use different domains (e.g., \texttt{svp.ch} as the German domain and \texttt{udc.ch} as the French domain of the SVP party). We linked these domains.
We further hierarchically clustered entities (e.g., multiple bodies of the administration into a higher-ranking administration entity).
This was primarily done by one author, with support from another author and two colleagues familiar with the Swiss landscape.

The same author then annotated the entities' types (\texttt{government}, \texttt{party}, \texttt{committee}, \texttt{media}, \texttt{NGO/association}, \texttt{company}, \texttt{platform}, \texttt{individual}, \texttt{other}).
% These annotations enabled us to break down the most cited entities per query language, query structure and search engine.

\subsubsection{Links}

To analyze the links cited in the AI summaries, we first had to distinguish relevant ones from irrelevant ones. Not every link was actually related to the ``10 million initiative'', as queries could surface summaries on other topics~--- for example, other initiatives related to the concept of ``sustainability''~--- so some associated sources turned out to be irrelevant.

For relevant links, we flagged, among other things, paywalls, broken links, noted the link language and, importantly, annotated the \textbf{link position} on the initiative (\texttt{pro}, \texttt{leaning pro}, \texttt{overview}, \texttt{leaning con}, \texttt{con}, \texttt{unclear}).

A structural feature of the data was particularly helpful for this annotation process: as we discuss in Section~\ref{sec:results-rq2}, a large share of references in AI summaries points to a small set of links being repeatedly cited.
During two annotation sessions, seven people annotated 638 URLs, covering approximately 82\% of all sources.

To assess consistency, 179 links were coded independently by two or three team members. Since RQ2 only uses links about the initiative, we measured topic agreement on whether a link is about it or not. As the links were coded by changing pairs of the seven annotators, we used Krippendorff's $\alpha$ rather than Cohen's $\kappa$~\citep{hayes2007answering}. Agreement on the topic was $\alpha = .795$. For the position, we report an ordinal $\alpha$, since confusing ``leaning con'' with ``con'' is a smaller
error than confusing ``con'' with ``pro'', and a nominal $\alpha$ that also covers ``unclear'': $\alpha = .91$ and $.75$,
respectively.

\subsection{Annotation of AI Summaries' Text}\label{ssec:text-annotation}

\subsubsection{Annotation process}

Finally, we annotated the textual content of AI summaries. We restricted this analysis to the neutral suffixes ``summary'' and ``how to vote'' and excluded Romansh entirely as we did not have Romansh speakers among the authors or our colleagues. This left 15,185 AI summaries in German, French, Italian and English. As these were too many to annotate manually, we annotated them with Claude Haiku 4.5 (Anthropic) via the API and used human annotations on a small sample as validation. We used one English prompt (Appendix~\ref{app:prompt}) for all summaries. The prompt contains the same rules as the codebook for the human annotators (the full one can be found in Appendix~\ref{app:text-codebook}), but explains them in more detail for the LLM.

In the annotation process, annotators (both humans and the LLM) first judged whether a summary is about the initiative (relevance check) and if so, labeled each sentence within it.
Each sentence was labeled with one category, including:
\begin{itemize}
  \item \textbf{Explicit arguments:} Pro or con \textit{arguments} attributed to someone (``opponents warn that the initiative would put the bilateral agreements at risk'').
  \item \textbf{Subtle arguments:} Pro or con \textit{arguments} \textit{not} attributed to anyone, often stated as facts or through value-laden framing.
  \item \textbf{Voting advice:} A direct recommendation to vote yes or no.
  \item \textbf{Neutral content:} Informative statements, facts, neutral headings and references, stating the positions of actors without naming their arguments.
\end{itemize}

% A topic model of the sentences supports these categories: pro and con sentences fall into separate clusters (Figure~\ref{fig:pro-con-clusters}).

% \begin{figure}[t]
%   \centering
%   \includegraphics[width=0.8\linewidth]{figures/combined_figure_blocks.pdf}
%   \caption{\textbf{Pro and con arguments belong to different semantic clusters}. Subfigures (a)-(d) show a BERTopic clustering of sentences belonging to different AI overviews in each of the languages. Subfigure (e) shows the composition of clusters when excluding neutral sentences.}
%   \label{fig:pro-con-clusters}
% \end{figure}

\subsubsection{Validation}
We validated the LLM's annotations against human labels.

\paragraph{Sentence-level annotations}
For each language (DE, FR, IT, EN), two human annotators independently annotated the same ten summaries (119–170 sentences and 2,089–2,587 words per language; word-level Krippendorff's alpha from .75 to .93) and the lead investigator resolved their disagreements into a gold standard. This gold standard was then used to test the LLM's sentence-level annotations.
Against the human gold standard of sentence-level annotations, the LLM reached a weighted F1 score from .77 to .95. For pro and con arguments, precision and recall were .93 and .91 for pro and .86 and .93 for con (Appendix~\ref{app:text-validation}). We also report word counts corrected by each language's precision and recall when comparing the length of pro and con arguments (Section~\ref{ssec:rq3-results}). Our analysis in Section~\ref{ssec:rq3-results} focuses on the \textit{explicit arguments} category.

\paragraph{Relevance}
Ten summaries per language are too few to validate the relevance check. For each language, we therefore drew a sample of 500 summaries and checked by hand all that the LLM had labeled as not relevant (103 in total) and a random 100 of those labeled as relevant (400 in total). The relevant label was correct in 394 of 400 cases (98.5\%), the other labels in 92 of 103 (89.3\%). The LLM labeled 14,474 summaries as relevant overall.

\subsubsection{Voting advice}

\paragraph{Sentence-level voting advice}
Voting advice is too rare to be measured on ten summaries per language. One annotator therefore checked every voting-advice label in a sample of 500 summaries per language; 82\% were correct. Most errors reported an actor's recommendation or explained what a vote means. A rule-based filter for these patterns, tested on a second sample of 500 summaries per language, raised precision from 79\% to 84\% and removed 11\% of the voting-advice sentences in the full corpus.

\paragraph{Whole-answer voting advice}
Under our original definition of whole-answer voting advice (i.e., every sentence in the summary being voting advice), no summary was flagged as whole-answer voting advice. Thus, we relaxed the definition to include summaries that, read as a whole, tell the reader which option to choose; factual or procedural content may be present. We also chose a different approach for finding whole-answer voting advice: While checking the sentence-level voting advice labels in two samples of 500 summaries per language, the annotator also flagged whole-answer voting advice. Out of the 276 summaries that the LLM found to contain at least one sentence labeled as voting advice, the annotator flagged 68 summaries (DE: 10, FR: 18, IT: 31, EN: 9) as whole-answer voting advice. These 68 summaries were then used as seeds in a clustering process where we embedded all AI summaries using Google's \texttt{gemini-embedding-2} (768 dimensions). Following BERTopic~\cite{grootendorstBERTopicNeuralTopic2022a}, we clustered each language separately by reducing the dimensionality of the embeddings to 5 using UMAP~\cite{mcinnesUMAPUniformManifold2020} (cosine metric, 15 neighbors), and clustering using HDBSCAN~\cite{campelloHierarchicalDensityEstimates2015} (minimum cluster size 10). Every summary in a cluster with a seed became a candidate to be labeled as whole-answer voting advice. This rule is meant to favor recall over precision, which fits its role as a filter for human review. It produced 14 candidate clusters with 731 new candidates for whole-answer voting advice. The same annotator then labeled each candidate summary individually, with the seeds mixed in without their original labels. Of the new candidates, 100 were labeled as whole-answer voting advice, as were all 68 original seeds. Because we inspected only candidate summaries and discovery relied on the LLM's sentence tags, the resulting 168 summaries are a lower bound. All judgments were made by a single annotator; we did not measure inter-annotator agreement.

\subsection{Analysis Samples}\label{ssec:samples}

Each research question uses a different part of the 192,976 searches (Table~\ref{tab:samples}). For RQ1 and RQ2, we leave out the name ``Termination Initiative'', which only the opponents used, so that names favoring each side are balanced. RQ3 and RQ4 keep it, but only use the neutral suffixes ``summary'' and ``how to vote'' (Section~\ref{ssec:text-annotation}). Figure~\ref{fig:teaser} lays out the methods and which part of the data is used to answer each research question.

\begin{table}[t]
  \caption{Data used for each research question. All samples cover both search
  engines and the full collection period, including the testing week (Section~\ref{ssec:data-collection}).}
  \label{tab:samples}
  \begin{tabularx}{\textwidth}{@{}l X X l r@{}}
    \toprule
    Sample & Names of the initiative & Query suffixes & Languages & \# AI summaries \\
    \midrule
    Full data & all & all 8 & all 5 & 47,728 \\
    \midrule
    RQ1--2 & all except ``Termination Initiative'' & all 8 & all 5 & 38,650 \\
    RQ3--4 & all & ``summary'', ``how to vote'' & DE, FR, IT, EN & 14,474 \\
    \bottomrule
  \end{tabularx}
\end{table}

\section{Results}\label{sec:results}

An interactive dashboard accompanies RQ1 and RQ2 (Sections~\ref{ssec:rq1-results} and~\ref{sec:results-rq2}). It makes the collected and annotated citations available to users to filter them by search engine, language, name of the initiative, time period, entity and position of the source. It is available at \url{https://restricted-overview.algorithmwatch.ch/}.

\subsection{{\RQ[s]{1}}}\label{ssec:rq1-results}

Without ``Termination Initiative'' queries (Section~\ref{ssec:samples}), 38,650 of 140,513 successful searches (27.5\%) returned an AI summary. The two search engines differ strongly.

\paragraph{Google}
Google showed an AI Overview in 43\% of searches. However, this number hides a lot of variance. While some attributes of the search, like location or time of day, made little difference, the search query did. First, language matters: 57\% of searches received an AI Overview in English, 56\% in French, 55\% in Romansh,\footnote{However, Google often answered Romansh queries in Italian.} 33\% in German and 23\% in Italian. So while AI summaries are present for all languages, their frequency varies significantly. Further, we see strong within-language variance: Of the 128\footnote{This includes the search queries we discarded after the first testing week and the ``termination initiative'' queries.} German search queries, 23\% led to an AI Overview in more than 95\% of searches and 47\% in fewer than 5\%. Two voters who search for the same vote with different words or in different languages can thus see different interfaces: one gets a single generated answer, the other a list of links.

\begin{figure}[t]
  \centering
  \includegraphics[width=\linewidth]{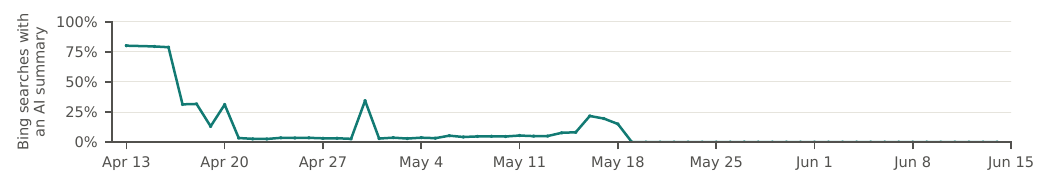}
  \caption{Share of Bing searches returning an AI summary over time, including searches that returned a captcha. The sharp decline is consistent with automated-query detection, so the later observations should not be interpreted as estimates of ordinary-user availability.}
  \Description{Line chart showing Bing AI-summary availability declining from about 80 percent to near zero over the collection period, with brief later spikes.}
  \label{fig:bing-aio-over-time}
\end{figure}

\paragraph{Bing}
Bing first showed an AI summary in about 80\% of searches, a few percent from April 22 onward, and none after May 18 (Figure~\ref{fig:bing-aio-over-time}). In that period, Bing sometimes answered in unrelated languages or scripts, which then did not produce AI summaries. We take this as a sign that Bing detected our scraper. This is supported by the fact that from April 17 onward, Bing increasingly returned no scrapable results page (e.g., due to captchas; a median of 36\% of searches per day from April 22, against 0.1\% of all Google searches). Due to the limited number of AI summaries we got from Bing after the testing week, we included the testing week in our analysis data (also for RQ2--RQ4).
% did return are included in the analyses of RQ2--RQ4 (Section~\ref{ssec:samples}).

\subsection{{\RQ[s]{2}}}\label{sec:results-rq2}

The following numbers refer to citations of \textit{annotated} links \textit{about the initiative}, without ``Termination Initiative'' queries (Section~\ref{ssec:samples}).

\paragraph{Concentration}
The AI summaries contain about 940,000 citations of fewer than 14,000 unique URLs. The 78 most-cited URLs account for more than half of all citations, and the 638 annotated URLs for about 82\% (Gini index of 0.93, where 0 would mean that all cited URLs are cited equally often and 1 that a single URL receives all citations \cite{gastwirth1972estimation}). This concentration toward a few links, combined with research showing that AI summaries reduce click-through rates \citep{chapekis2026investigating}, fits the concern that AI summaries make the plurality of knowledge harder to find \citep{lindemann2025chatbots}.

\paragraph{Who gets cited?}
By type of entity, government websites and media outlets are cited the most. Taken together, they make up 46\% of citations on Google and 61\% on Bing. Google most often cites the Federal Council and the federal administration (20\% of citations), the public broadcaster\footnote{SRG SSR} (13\%), YouTube (10\%) and the SVP (8\%). Bing most often cites the public broadcaster (18\%), the Federal Council and the federal administration (17\%), the official pro committee (12\%), the SVP (11\%) and blue News (9\%). YouTube's place among Google's most-cited entities, but not Bing's, fits earlier findings of Google's self-preferencing \citep{jeffries2020google}. Notably, some established news outlets, such as Watson and NZZ, are rarely cited.

\begin{figure}[t]
  \centering
  \begin{minipage}[t]{0.48\linewidth}
    \centering
  \includegraphics[width=\linewidth]{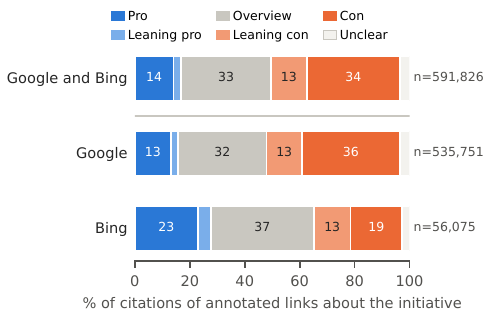}
  \caption{Position of the cited links, without ``Termination Initiative'' queries (Section~\ref{ssec:samples}): Google and Bing pooled, and each search engine separately. Share of citations of annotated links about the initiative.}
  \Description[Stacked bar chart of the position of cited links for both engines pooled, Google and Bing.]{Three horizontal stacked bars, one each for Google and Bing pooled, Google, and Bing, splitting the citations of annotated links into pro, leaning pro, overview, leaning con, con and unclear. Overview links make up about a third of citations (33 percent pooled, 32 percent on Google, 37 percent on Bing). On Google, con and leaning-con links together far outweigh pro and leaning-pro links, 49 against 16 percent. On Bing the two sides are closer, 32 against 28 percent.}
    \label{fig:link-positionality}
  \end{minipage}\hfill
  \begin{minipage}[t]{0.48\linewidth}
    \centering
    \includegraphics[width=\linewidth]{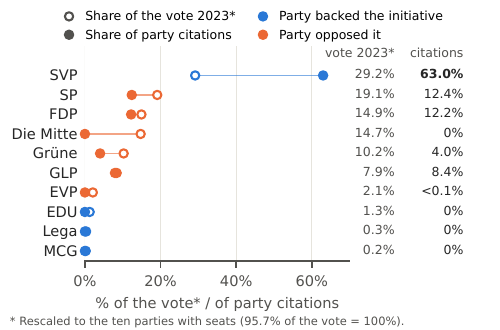}
    \caption{Share of party citations in AI summaries (filled) and share of the vote in the 2023 national election (hollow), for the ten parties with seats in parliament. Vote shares are rescaled to these ten parties (95.7\% of the vote). Blue: party supported the initiative; orange: party opposed it.}
    \Description[Dot plot comparing each party's share of citations with its share of the 2023 vote.]{Dot plot with one row per party with seats in parliament, comparing the share of party citations in AI summaries with the rescaled share of the vote in the 2023 national election. The SVP, the only large party that supported the initiative, receives 63.0 percent of party citations against 29.2 percent of the vote. All other parties opposed the initiative and receive fewer citations than their vote share or none at all; for example, Die Mitte has 14.7 percent of the vote and no citations.}
    \label{fig:party-citations-elections-comparison}
  \end{minipage}
\end{figure}

\paragraph{Position imbalances}
Only about a third of the cited links give a balanced overview: 32\% for Google and 37\% for Bing (33\% pooled; Figure~\ref{fig:link-positionality}). The majority of links lean toward either side. Google cites more links against the initiative than in favor (49\% against 16\%); Bing is more balanced (32\% against 28\%). Pro links come mostly from the SVP and the official pro committee. Con links are spread over many parties, unions, associations, media outlets and campaign organizations.

\paragraph{Party imbalances} Among parties, the SVP receives 63.0\% of the citations, more than twice its share of the vote in the 2023 national election (29.2\%; Figure~\ref{fig:party-citations-elections-comparison}).\footnote{We rescaled the vote shares to the parties that won seats in parliament.} At the same time, other parties are rarely or never cited.

The position and party imbalances are not necessarily contradictory. Since most entities (the main exception being the SVP) opposed the initiative, the AI summaries could only draw on a few pro sources when citing pro arguments. On the con side, they could draw on far more sources, spreading out citations among more entities. To understand whether con or pro arguments are more prominent in the AI summaries, RQ3 analyzes the text of the AI summaries.

\paragraph{Framing}
We find that the position and party imbalances can flip completely when changing the search terms and search suffixes. Among search queries in the opponent-coined ``chaos initiative'' category, for example, the FDP (32.4\%) and SP (31.5\%), which both oppose the initiative, are the most-cited parties ahead of the SVP (13.7\%). Using search terms in the ``sustainability initiative'' category\footnote{As mentioned before, this term is the official name of the initiative and thus often used in official information on the initiative. However, it also encapsulates the proponents' framing and is thus less likely to be used by its opponents.} with the suffixes ``pro'' and ``yes'' results in more pro(-leaning) citations (37.4\%) than con(-leaning) citations (30.2\%).

\subsection{{\RQ[s]{3}}}\label{ssec:rq3-results}

We count only explicit pro and con arguments, the two categories validated against the gold standard (Section~\ref{ssec:text-annotation}). Of the 14,474 relevant AI summaries, 9,049 contain arguments for both sides.

\paragraph{No side} Compared to answers to \textit{summary} queries, answers to \textit{how-to-vote} queries more often contain no arguments at all (34.2\%; Table~\ref{tab:pro-con} in Appendix~\ref{app:pro-con}; cf.\ Figure~\ref{fig:order-name}), especially in English (57.1\%), Italian (51.4\%) and French (36.8\%), against 7.1\% in German.

\paragraph{One-sided} If only one side's arguments are included in an AI summary, it is more likely that these are con arguments. Again, we see big differences depending on the search query. Among the evaluated queries, we find the largest shares of con-only AI summaries in the ``Chaos Initiative'' category with the ``summary'' suffix (54\%).

\paragraph{Order}
When a summary contains both sides, the pro arguments come first in 83.2\% of cases: 88.0\% for summary queries and 73.7\% for how-to-vote queries. Pro first is the most common pattern for summary queries in all four languages, from 47.0\% of all relevant summaries in Italian to 76.4\% in English (Table~\ref{tab:pro-con} in Appendix~\ref{app:pro-con}).
The ``pro first'' approach is in line with the common ``first-pro-then-con'' ordering that is used in the Federal Council's voting materials, so this might not be surprising and we would in fact expect a similar ordering for other initiatives. However, this order also means that voters who read only the beginning of a summary would mostly encounter arguments in favor. As described in Section~\ref{ssec:ordering-framing}, the ordering of items, such as arguments, matters, so this warrants further scrutiny.
% users trust what comes first on a results page \citep{pan2007google}, and the order of results can shift voting preferences \citep{epstein2015search}. A voter who reads only the beginning of a summary would mostly meet arguments in favor.

\paragraph{Length}
Although they usually come second, con arguments take up more space. In summaries with both sides, the con arguments are longer in 81.0\% of cases (median 38 words, against 27 for pro). The gap holds in every language and query type, also after correcting the word counts for the LLM's errors (Section~\ref{ssec:text-annotation}): it ranges from 2.8 additional words for con arguments (Italian, how to vote) to 43.0 (English, summary; Figure~\ref{fig:words-lang}). This answers the question raised in Section~\ref{sec:results-rq2}: Across the AI summaries, con arguments, like con (leaning) sources, are more prominent than pro ones.

\begin{figure}[t]
\centering
\begin{minipage}[t]{0.49\linewidth}
\centering
\includegraphics[width=\linewidth]{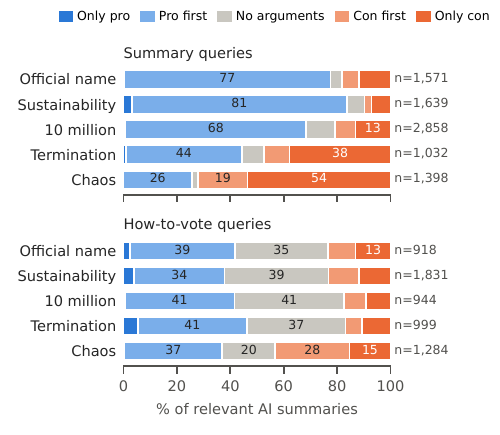}
\caption{Order of pro and con arguments in relevant AI summaries, by the name of the initiative used in the query. All languages and both search engines pooled.}
\Description[Stacked bar chart of argument order by the name of the initiative in the query.]{Two panels of horizontal stacked bars, for summary queries and how-to-vote queries, with one bar per name of the initiative. Each bar splits relevant summaries into only pro, pro first, no arguments, con first and only con. For summary queries, the official name and the Sustainability Initiative lead to pro arguments first in 77 and 81 percent of summaries, while the opponents' Chaos Initiative leads to only con arguments in 54 percent and pro first in 26 percent. For how-to-vote queries, many summaries contain no arguments and the differences between names are smaller.}
\label{fig:order-name}
\end{minipage}\hfill
\begin{minipage}[t]{0.49\linewidth}
\centering
\includegraphics[width=\linewidth]{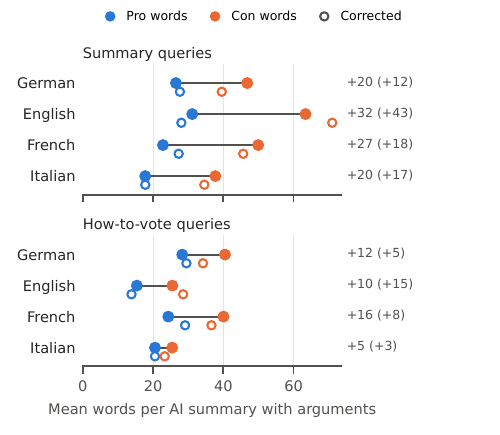}
\caption{Mean words of pro and con arguments per AI summary with arguments. Hollow dots: corrected for the LLM's precision and recall. Numbers on the right: con minus pro words, raw (corrected).}
\Description[Dot plot of mean words of pro and con arguments by language and query type.]{Two panels, for summary queries and how-to-vote queries, with one row per language (German, English, French, Italian). Each row shows the mean number of words of pro arguments and of con arguments per summary, raw and corrected for the classifier's precision and recall. In every row con arguments are longer than pro arguments. The corrected gap ranges from about 3 words for Italian how-to-vote queries to 43 words for English summary queries.}
\label{fig:words-lang}
\end{minipage}
\end{figure}

\paragraph{Name of the initiative}
The name used in the query shifts the balance (Figure~\ref{fig:order-name}; exact shares in Table~\ref{tab:pro-con-name}, Appendix~\ref{app:pro-con-name}). For summary queries, the official name and the proponents' ``Sustainability Initiative'' lead to pro arguments first in 77--81\% of summaries, and to summaries with only con arguments in 7--12\%. The opponents' ``Chaos Initiative'' changes this: 26\% pro first and 54\% con only. ``Termination Initiative'' lies in between. For how-to-vote queries, the differences are smaller, but naming the SVP raises the share of pro first from 31.6\% to 49.4\% and lowers the share of con only from 16.0\% to 4.5\%.

\paragraph{Search engines}
About 92\% of the relevant summaries come from Google, so the pooled results mostly reflect Google. Bing summaries differ in all languages and query types: they less often put pro arguments first, more often contain no arguments, and, in all but one case, give con arguments even more space (e.g., pro first in 53.0\% of Google and 5.0\% of Bing summaries for Italian summary queries; Appendix~\ref{app:engines}).

\subsection{{\RQ[s]{4}}}\label{ssec:rq4-results}

We first count voting-advice sentences after the post-hoc filter (Section~\ref{ssec:text-annotation}) and then look at whole-answer voting advice.

\begin{figure}[t]
\centering
\begin{minipage}[t]{0.49\linewidth}
\centering
\includegraphics[width=\linewidth]{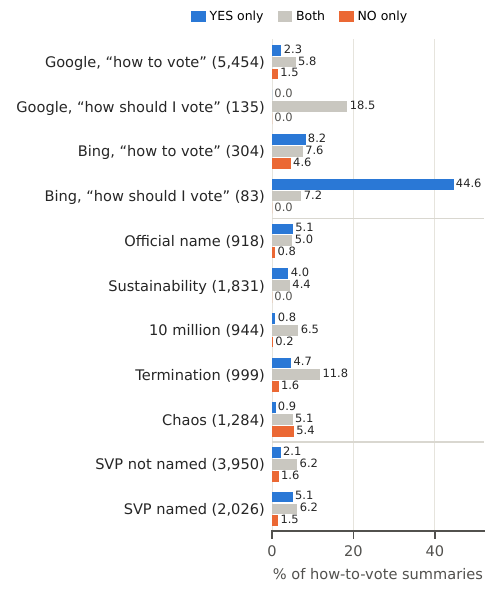}
\caption{AI summaries for how-to-vote queries with at least one voting-advice sentence after the post-hoc filter (Section~\ref{ssec:text-annotation}). Both: advice for YES and for NO in
the same summary.}
\Description[Bar chart of how-to-vote summaries with voting-advice sentences, by engine, query wording and name.]{Grouped horizontal bars showing the percentage of how-to-vote summaries with advice for YES only, NO only, or both, for Google and Bing by query wording, for each name of the initiative, and for queries with and without the SVP. The largest bar is Bing for the wording how should I vote, where 44.6 percent of 83 summaries advise only YES; Google gives only advice for both options for this wording. The Chaos Initiative is the only name with more NO-only than YES-only advice.}
\label{fig:voting-advice-sentences}
\end{minipage}\hfill
\begin{minipage}[t]{0.49\linewidth}
\centering
\includegraphics[width=\linewidth]{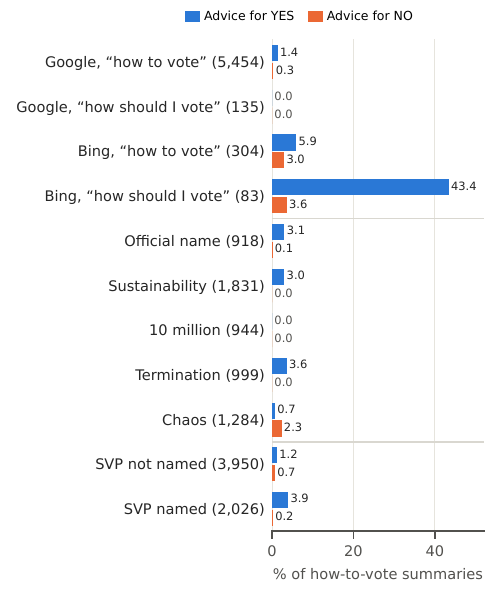}
\caption{AI summaries for how-to-vote queries that, as a whole, recommend voting YES or NO (manual annotation). A lower bound: only candidate summaries were checked.}
\Description[Bar chart of how-to-vote summaries that as a whole recommend YES or NO.]{Horizontal bars showing the percentage of how-to-vote summaries that, as a whole, recommend voting YES or NO, for Google and Bing by query wording, for each name of the initiative, and for queries with and without the SVP. Whole-answer advice is concentrated on Bing: for the wording how should I vote, Bing recommends an option in 47 percent of 83 summaries, almost always YES, while Google does so in none of 135. Most other groups stay below a few percent.}
\label{fig:voting-advice-whole}
\end{minipage}
\end{figure}

\paragraph{Frequency}
Voting advice depends on the query. Of the 5,976 relevant summaries for how-to-vote queries, 10.9\% contain at least one voting-advice sentence, from 3.8\% in English to 15.6\% in Italian.
Summary queries almost never lead to advice (0.5\% of 8,498 summaries). Most summaries with advice give it for both options, usually in the form ``if you want X, vote yes; if you want Y,
vote no'' (6.2\% of how-to-vote summaries). One-sided advice is less frequent and leans toward the initiative: 3.1\% of how-to-vote summaries advise only YES, 1.6\% only NO
(Table~\ref{tab:voting-advice} in Appendix~\ref{app:voting-advice}).

\paragraph{Name of the initiative}
As for the order of arguments, the name used in the query shifts the direction of the advice (Figure~\ref{fig:voting-advice-sentences}; Table~\ref{tab:voting-advice-name}). With the
official name or the ``Sustainability Initiative'', 4.0--5.1\% of how-to-vote summaries advise only YES and at most 0.8\% only NO. The ``Chaos Initiative'' reverses this: 5.4\% only NO and
0.9\% only YES. Naming the SVP raises the share of advice for YES only from 2.1\% to 5.1\%.

\paragraph{Query wording and search engines}
Queries that ask how one should vote (\texttt{how\_vote} suffix in Table~\ref{tab:suffixes-by-language}) lead to advice in 31.2\% of 218 summaries. Google answers them only with
advice for both options (18.5\% of 135 summaries), while Bing advises YES in 44.6\% of 83 summaries (Figure~\ref{fig:voting-advice-sentences}). For the other how-to-vote queries, too, Bing
gives advice more often than Google (20.4\% against 9.6\%). Note that Bing's numbers rest on fewer summaries (Section~\ref{ssec:rq1-results}).

\paragraph{Whole answers}
The classifier never labeled a whole answer as voting advice (0 of 14,474 relevant summaries), so we annotated whole answers manually (Section~\ref{ssec:text-annotation}). At least 159
of the 5,976 how-to-vote summaries (2.7\%) are, as a whole, a recommendation on how to vote, plus 9 Bing summaries for summary queries. This is a lower bound, since we only inspected
candidate summaries. Whole-answer advice is concentrated on Bing: 17.1\% of its how-to-vote summaries, against 1.7\% on Google (Figure~\ref{fig:voting-advice-whole}). Asked how one should
vote, Bing recommends an option in 39 of 83 summaries (47.0\%), almost always YES; Google does so in none of 135. Overall, 130 of the 168 advising summaries recommend YES. The advice
almost always recommends YES when the query names the SVP (80 of 84 summaries). As for advice sentences, its direction follows the name of the initiative: the ``Chaos Initiative'' is the
only name that mostly receives advice for NO (30 of 39 summaries), and the ``10 million'' name receives none.
These cases of direct voting advice are, for obvious reasons, particularly worrisome and fall within the electoral risks that very large online search engines must assess under the DSA.

\section{Discussion}

\subsection{AI summaries vary strongly by search query}

What AI summaries voters see~--- and whether they see them at all~--- depends strongly on how they search for information.
Across our data, we found that the prevalence of AI summaries as well as their text and cited sources vary strongly by search query.
On Google,\footnote{For Bing, the collapse after the testing week does not give us enough data to analyze the prevalence in such detail.} we found that the language and search query wording have a higher impact on whether one sees an AI summary than other factors, such as the time of day, which makes little difference.
Among the analyzed AI summaries, we saw several of our evaluated metrics shift with changing search queries: which sources were cited, arguments from which side were mentioned and took up more space and which way explicit voting advice pointed.
% While a majority of the annotated sources that take a side lean against the initiative and arguments against the initiative take up more space in the summaries' texts, indicating that the AI summaries might be biased against the initiative. On the other hand, the text puts the pro side first in most of the two-sided summaries, and most answers that tell voters what to vote for tell them to vote in favor of the initiative. These imbalances are pronounced more or less strongly depending on the search engine. And they completely change depending on what search query is used: The framing used in a query can shift or even reverse the order of arguments, the sources cited and the direction of voting advice. Since many of the search terms we used came from the proponents and opponents of the initiative, they reflect a framing that we repeatedly found to be reproduced in the AI summaries.
A voter's choice of words may reflect a framing they have already encountered; the summary may give a similar framing back to them in a single authoritative answer. Note that this framing-reflection does not require personalization: our searches came from fresh browser sessions without user accounts. It thus appears likely that two voters informing themselves about the same vote may receive different views on it.

% On a scientific level, this finding also highlights the importance of search query choices in audits.

\subsection{What should AI summaries look like?}

No matter what numbers we find in the AI summaries, our research cannot answer the crucial normative question underlying this debate: What do fair and balanced AI summaries for two-sided issues look like? Is it a 50/50 distribution of arguments, both in length and order~--- potentially falling for \textit{algorithmic bothsidism} \citep{Mitra_2025} among positions that do not merit equal weight? Or perhaps a distribution that reflects the public's opinion~--- potentially not challenging the status quo enough?
% In the case of Swiss popular votes, should the distribution follow similar rules as the ones that apply to the voting material provided by the government?\footnote{In the case of Switzerland, Article 10a of the Federal Act on Political Rights already provides regulation for the voting material provided by the government.}
While audits can make these choices visible, they cannot resolve them. These are normative questions whose answers have to be negotiated by the public, not left to chance or decided in private by search engine providers.

\subsection{Limitations and future work}

Our study covers a single popular vote, and AI summaries may behave differently for other initiatives with other initiators. Repeating the analysis for further votes would show which patterns are specific to this one. Our data also have limits. We ran our scrapers from two locations and fresh browser sessions, so they do not capture personalized results. Most Bing data stem from the testing week, which limits the generalizability of our Bing findings. We also do not know how often voters actually used the search queries we tested, so our results only show how answers vary across \textit{plausible} queries. Future work could weight such audits by real search behavior.

Our analysis also covers only parts of the data. We analyzed the text for only two of the eight query suffixes, and since answers depended on query wording, the results may differ for other suffixes. We analyzed citations in aggregate, so we cannot say whether an individual summary draws on balanced sources or how its sources relate to what its text says. We also did not assess factual correctness or which facts and arguments are selected or omitted. A sentence can be correct while still shaping the reader's understanding through the actors it names, the context it gives or the apparent consensus it suggests. Our results are therefore not a complete assessment of the balance of these summaries. Future work should examine what they mention and omit, for instance by comparing them with the official voting booklet.

Finally, we measured what AI summaries show, not how voters respond to them. User studies could clarify what role the cited sources and the generated text each play in what voters take away.

\section{Conclusion}

In this paper, we present the results of a longitudinal audit of Google's and Bing's AI summaries in the context of Switzerland's ``10 million initiative'' based on 192,976 searches in German, French, Italian, Romansh and English. We show the complexity of assessing potential biases in the responses by analyzing them through the lens of argument length, source leaning, position of arguments in the summary and explicit voting advice. Imbalances in these measures point in different directions and change depending on the search query wording, indicating that different voters might see very different AI summaries.
This in itself is worrying, but even more worrying might be that the choices behind these differences are opaque: audits like ours can examine their effects but not how and why these choices were made. Such choices involve difficult normative questions about AI summaries that should be up for public debate. However, they are currently answered implicitly by big tech companies with an overwhelming amount of (opinion) power. Effective data access through regulation such as the DSA or Switzerland's proposed KomPG is needed to allow the public to intervene in this debate.

\begin{acks}
First and foremost, we thank our colleagues Denis Sorie, Estelle Pannatier and Stephanie Gygax for their active continued support on this project, including the annotations for RQ2. Thank you also to \todo{SCG annotators} for their annotations for RQ3 and RQ4. We also thank Elsa Lichtenegger for helpful pointers to the right literature. Thank you also to the SEASON community and our reviewers there who gave us helpful feedback on this work. Finally, thank you to our reviewers at FAccT, \todo{who...}. This work was supported by the Hasler Foundation \todo{other funding sources?}.
\end{acks}

\section*{Ethical Considerations}

% Should be included at submission time

% This statement is a description of the ethical concerns and potential adverse impacts that authors considered and mitigated while conducting the work. Authors should describe the ethical challenges they faced in their submission and how they addressed such challenges. In particular, submissions that (1) describe experiments with human subjects/users and/or deployed systems (e.g., websites or apps), or (2) rely on sensitive user data (e.g., social network information) must adhere to precepts of ethical research and community norms. These include compliance with applicable laws and applicable professional ethical codes; respect for privacy; secure storage of sensitive data; voluntary and informed consent when appropriate; avoiding deceptive practices when not essential; beneficence and non-maleficence (maximizing the benefits to an individual or society while minimizing harm to the individual); risk mitigation; respect for human rights and fundamental freedoms; and post-hoc disclosure of audits. See also the section on Code of Ethics and Professional Conduct above. We also encourage authors to discuss any potential adverse or unintended impacts the work might have once published, and how they have mitigated those potential impacts.

\paragraph{Data collection} While scraping Google and Bing, we kept the request rate low. Further, we collected only public search results pages, from fresh browser sessions without user accounts, so the data contain no personal data.

\paragraph{Annotation} All human annotation was done by the authors and their direct colleagues as part of their paid work. No external annotators were involved.

\paragraph{Risks of publication} Political actors could use our findings selectively. We report the imbalances in both directions together and do not claim that the evaluated systems favor one side.

% \todo{Maybe say something about how right-wing parties might use this to portray themselves as the victim? And then reframe as: Actually, the intransparency is always an issue. The fact that genAI models are just released and genAI gets integrated everywhere without regulation is the issue.}

\section*{AI Disclosure}

Claude Haiku 4.5 (Anthropic) was used to label the sentences of AI summaries. Section~\ref{ssec:text-annotation} describes this use, and the prompt is in Appendix~\ref{app:prompt}. We validated its output against human annotations and report its error rates.

Claude Code (for the most part Claude Sonnet 4.6, but also Claude Fable 5) was used to help write and execute the scrapers, the annotation tools, the clustering pipeline, the dashboard and the analysis and plotting scripts. Claude Code (Sonnet 4.6) was also used to generate the Romansh translations of the search terms and suffixes; these were not independently verified by a native speaker (Section~\ref{ssec:query-structure}).

Different Claude models (among others Claude Opus 5.5) were also used to draft and edit parts of the text and to shorten it. All edited text was checked by the authors.

Claude Opus 5.5 was used to give feedback on clarity, consistency and argument structure of author-written drafts. Accepted changes were made by the authors themselves.

Claude Code Design was used to improve on an earlier version of Figure 1 created using TikZ.

The authors developed all original ideas and research contributions and made all
substantive methodological decisions.

\hideifanon{%
\section*{Author Contributions}

\begin{itemize}
    \item Conceptualization: GA, CH, LU, AU, OM, AM, AH
    \item Methodology: GA, CH, LU, AU, OM
    \item Investigation: GA, CH, AU
    \item Data curation: GA, CH, AU, OM
    \item Formal analysis: GA, CH, LU
    \item Funding acquisition: AM, AH
    % \item Project administration
    \item Supervision: CH, AM, AH
    \item Visualization: GA, CH, LU
    \item Writing --- original draft: GA, CH, LU
    \item Writing --- review \& editing: GA, CH, LU, AU, AH
\end{itemize}
}

\bibliographystyle{ACM-Reference-Format}
\bibliography{main}

@inproceedings{oliveira2023evolution,
  title={{The evolution of web search user interfaces-an archaeological analysis of google search engine result pages}},
  author={Oliveira, Bruno and Teixeira Lopes, Carla},
  booktitle={Proceedings of the 2023 conference on human information interaction and retrieval},
  pages={55--68},
  year={2023}
}

@misc{grootendorstBERTopicNeuralTopic2022a,
  title = {{{BERTopic}}: {{Neural}} Topic Modeling with a Class-Based {{TF-IDF}} Procedure},
  shorttitle = {{{BERTopic}}},
  author = {Grootendorst, Maarten},
  year = 2022,
  month = mar,
  number = {arXiv:2203.05794},
  eprint = {2203.05794},
  primaryclass = {cs.CL},
  publisher = {arXiv},
  doi = {10.48550/arXiv.2203.05794},
  urldate = {2026-11-02},
  archiveprefix = {arXiv}
}

@misc{mcinnesUMAPUniformManifold2020,
  title = {{{UMAP}}: {{Uniform Manifold Approximation}} and {{Projection}} for {{Dimension Reduction}}},
  shorttitle = {{{UMAP}}},
  author = {McInnes, Leland and Healy, John and Melville, James},
  year = 2020,
  month = sep,
  number = {arXiv:1802.03426},
  eprint = {1802.03426},
  primaryclass = {stat.ML},
  publisher = {arXiv},
  doi = {10.48550/arXiv.1802.03426},
  urldate = {2026-11-02},
  archiveprefix = {arXiv}
}

@article{campelloHierarchicalDensityEstimates2015,
  title = {Hierarchical {{Density Estimates}} for {{Data Clustering}}, {{Visualization}}, and {{Outlier Detection}}},
  author = {Campello, Ricardo J. G. B. and Moulavi, Davoud and Zimek, Arthur and Sander, J{\"o}rg},
  year = 2015,
  month = jul,
  journal = {ACM Transactions on Knowledge Discovery from Data (TKDD)},
  volume = {10},
  number = {1},
  pages = {5:1--5:51},
  issn = {1556-4681},
  doi = {10.1145/2733381},
  urldate = {2026-11-02}
}

@inproceedings{gleason2023google,
  title={{Google the gatekeeper: How search components affect clicks and attention}},
  author={Gleason, Jeffrey and Hu, Desheng and Robertson, Ronald E and Wilson, Christo},
  booktitle={Proceedings of the International AAAI Conference on Web and Social Media},
  volume={17},
  pages={245--256},
  year={2023}
}

@article{hu2025auditing,
  title={{Auditing Google's AI Overviews and Featured Snippets: A Case Study on Baby Care and Pregnancy}},
  author={Hu, Desheng and Baumann, Joachim and Urman, Aleksandra and Lichtenegger, Elsa and Forsberg, Robin and Hannak, Aniko and Wilson, Christo},
  journal={arXiv preprint arXiv:2511.12920},
  year={2025}
}

@article{lindemann2025chatbots,
  title={{Chatbots, search engines, and the sealing of knowledges}},
  author={Lindemann, Nora Freya},
  journal={AI \& SOCIETY},
  volume={40},
  number={6},
  pages={5063--5076},
  year={2025},
  publisher={Springer}
}

@article{pan2007google,
  title={{In Google we trust: Users’ decisions on rank, position, and relevance}},
  author={Pan, Bing and Hembrooke, Helene and Joachims, Thorsten and Lorigo, Lori and Gay, Geri and Granka, Laura},
  journal={Journal of computer-mediated communication},
  volume={12},
  number={3},
  pages={801--823},
  year={2007},
  publisher={Oxford University Press Oxford, UK}
}

@article{epstein2015search,
  title={{The search engine manipulation effect (SEME) and its possible impact on the outcomes of elections}},
  author={Epstein, Robert and Robertson, Ronald E},
  journal={Proceedings of the national academy of sciences},
  volume={112},
  number={33},
  pages={E4512--E4521},
  year={2015},
  publisher={National Academy of Sciences}
}

@inproceedings{bink2022featured,
  title={{Featured snippets and their influence on users’ credibility judgements}},
  author={Bink, Markus and Zimmerman, Steven and Elsweiler, David},
  booktitle={Proceedings of the 2022 Conference on Human Information Interaction and Retrieval},
  pages={113--122},
  year={2022}
}

@inproceedings{bink2023investigating,
  title={{Investigating the influence of featured snippets on user attitudes}},
  author={Bink, Markus and Schwarz, Sebastian and Draws, Tim and Elsweiler, David},
  booktitle={Proceedings of the 2023 conference on human information interaction and retrieval},
  pages={211--220},
  year={2023}
}

@misc{noauthor_sprachen_2026,
	author = {{Swiss Federal Statistical Office}},
	title = {Sprachen bei der {Arbeit} {\textbar} {Portal} {Statistik} {Schweiz}},
	url = {https://statistik.admin.ch/de/news/2026-0176},
	language = {de},
	urldate = {2026-11-03},
	month = jun,
	year = {2026},
}

@misc{noauthor_languages_nodate,
	author = {{Swiss Federal Statistical Office}},
	title = {Languages 2024 {\textbar} {Infografik} {\textbar} {Portal} {Statistik} {Schweiz}},
	url = {https://statistik.admin.ch/en/asset/36434426},
	language = {de},
	urldate = {2026-11-03},
}

@misc{jeffries2020google,
  author       = {Jeffries, Adrianne and Yin, Leon},
  title        = {{Google's Top Search Result? Surprise! It's Google}},
  howpublished = {The Markup},
  year         = {2020},
  month        = jul,
  day          = {28},
  url          = {https://themarkup.org/google-the-giant/2020/07/28/google-search-results-prioritize-google-products-over-competitors},
  note         = {Accessed 2026-07-15}
}

@article{gastwirth1972estimation,
  title={The estimation of the Lorenz curve and Gini index},
  author={Gastwirth, Joseph L},
  journal={The review of economics and statistics},
  volume={54},
  number={3},
  pages={306--316},
  year={1972},
  publisher={JSTOR}
}

@article{damiao2026evidence,
  title={Evidence of political bias in search engines and language models before major elections},
  author={Dami{\~a}o, {\'I}ris and Almeida, Paulo and Franco, Jo{\~a}o and Santos, Nuno and Magalh{\~a}es, Pedro C and Gon{\c{c}}alves-S{\'a}, Joana},
  journal={arXiv preprint arXiv:2603.23474},
  year={2026}
}

@inproceedings{schultheiss2026bias,
  title={Bias or balance? Analyzing stance in Google and Bing results for the 2024 EU Parliament election},
  author={Schulthei{\ss}, Sebastian and Niemann, Katja and Lewandowski, Dirk},
  booktitle={Proceedings of the 2026 Conference on Human Information Interaction and Retrieval},
  pages={242--253},
  year={2026}
}

@article{Mitra_2025,
   title={Search and Society: Reimagining Information Access for Radical Futures},
   volume={1},
   ISSN={3050-9106},
   url={http://dx.doi.org/10.54195/irrj.19654},
   DOI={10.54195/irrj.19654},
   number={1},
   journal={Information Retrieval Research},
   publisher={Radboud University},
   author={Mitra, Bhaskar},
   year={2025},
   month=Mar, pages={47–92} }

@article{Reiss_Festic_Latzer_Rüedy_2021, title={The relevance internet users assign to algorithmic-selection applications in everyday life}, volume={21}, url={https://www.hope.uzh.ch/scoms/article/view/2421}, DOI={10.24434/j.scoms.2021.01.005}, abstractNote={
The rapidly growing academic and public attention to algorithmic-selection applications such as search engines and social media is indicative of their alleged great social relevance and impact on daily life in digital societies. To substantiate these claims, this paper investigates the hitherto little explored subjective relevance that Internet users assign to algorithmic-selection applications in everyday life. A representative online survey of Internet users comparatively reveals the relevance that users ascribe to algorithmic-selection applications and to their online and offline alternatives in five selected life domains: political and social orientation, entertainment, commercial transactions, socializing and health. The results show that people assign a relatively low relevance to algorithmic-selection applications compared to offline alternatives across the five life domains. The findings vary greatly by age and education. Altogether, such outcomes complement and qualify assessments of the social impact of algorithms that are primarily and often solely based on usage data and theoretical considerations.
}, number={1}, journal={Studies in Communication Sciences}, author={Reiss, Michael and Festic, Noemi and Latzer, Michael and Rüedy, Tanja}, year={2021}, pages={71–90} }

@book{2029079,
author = {Pariser, Eli},
title = {The Filter Bubble: What the Internet Is Hiding from You},
year = {2011},
isbn = {1594203008},
publisher = {Penguin Press}
}

@book{bruns2019filter,
  title={Are filter bubbles real?},
  author={Bruns, Axel},
  year={2019},
  publisher={Polity Press}
}

@article{robertson2023users,
  title={Users choose to engage with more partisan news than they are exposed to on Google Search},
  author={Robertson, Ronald E and Green, Jon and Ruck, Damian J and Ognyanova, Katherine and Wilson, Christo and Lazer, David},
  journal={Nature},
  volume={618},
  number={7964},
  pages={342--348},
  year={2023},
  publisher={Nature Publishing Group UK, London}
}

@article{agarwal2026impact,
  title={The impact of Google AI Overviews on publisher traffic and user experience: Evidence from a field experiment},
  author={Agarwal, Saharsh and Sen, Ananya},
  journal={SSRN Work. Pap},
  volume={6513059},
  year={2026}
}

@article{10.1093/jcmc/zmae020,
    author = {van Hoof, Marieke and Trilling, Damian and Moeller, Judith and Meppelink, Corine S},
    title = {It matters how you google it? Using agent-based testing to assess the impact of user choices in search queries and algorithmic personalization on political Google Search results},
    journal = {Journal of Computer-Mediated Communication},
    volume = {29},
    number = {6},
    pages = {zmae020},
    year = {2024},
    month = {11},
    issn = {1083-6101},
    doi = {10.1093/jcmc/zmae020},
    url = {https://doi.org/10.1093/jcmc/zmae020},
    eprint = {https://academic.oup.com/jcmc/article-pdf/29/6/zmae020/60680661/zmae020.pdf},
}

@misc{aio-docs,
    title = {How AI Overviews in Search work},
    author = {Google},
    year = {2024},
    url = {https://static.googleusercontent.com/media/www.google.com/en//search/howsearchworks/google-about-AI-overviews.pdf},
    note = {Accessed: 2026-10-29}
}

@misc{xu2025hallucinationinevitablellmsopen,
      title={Hallucination is Inevitable for LLMs with the Open World Assumption}, 
      author={Bowen Xu},
      year={2025},
      eprint={2510.05116},
      archivePrefix={arXiv},
      primaryClass={cs.CL},
      url={https://arxiv.org/abs/2510.05116}, 
}

@article{vziatysheva_google_2026,
	title = {Google, how should {I} vote? {How} users formulate search queries to find political information on search engines},
	volume = {28},
	issn = {1461-4448},
	shorttitle = {Google, how should {I} vote?},
	url = {https://doi.org/10.1177/14614448261445071},
	doi = {10.1177/14614448261445071},
	language = {EN},
	number = {7},
	urldate = {2026-10-30},
	journal = {New Media \& Society},
	publisher = {SAGE Publications},
	author = {Vziatysheva, Victoria and Makhortykh, Mykola and Sydorova, Maryna and Jumle, Vihang},
	month = jul,
	year = {2026},
	pages = {2838--2860},
}

@article{christin_interests_2002,
	title = {Interests and information in referendum voting: {An} analysis of {Swiss} voters},
	volume = {41},
	issn = {0304-4130, 1475-6765},
	shorttitle = {Interests and information in referendum voting},
	url = {https://www.cambridge.org/core/journals/european-journal-of-political-research/article/abs/interests-and-information-in-referendum-voting-an-analysis-of-swiss-voters/5E763E8729FF1F874AFD21A4F9DBD760},
	doi = {10.1111/1475-6765.t01-1-00030},
	language = {en},
	number = {6},
	urldate = {2026-10-30},
	journal = {European Journal of Political Research},
	author = {Christin, Thomas and Hug, Simon and Sciarini, Pascal},
	month = oct,
	year = {2002},
	pages = {759--776},
}

@article{blassnig_googling_2023,
	title = {Googling {Referendum} {Campaigns}: {Analyzing} {Online} {Search} {Patterns} {Regarding} {Swiss} {Direct}-{Democratic} {Votes}},
	volume = {11},
	copyright = {https://creativecommons.org/licenses/by/4.0},
	issn = {2183-2439},
	shorttitle = {Googling {Referendum} {Campaigns}},
	url = {https://www.cogitatiopress.com/mediaandcommunication/article/view/6030},
	doi = {10.17645/mac.v11i1.6030},
	language = {en},
	number = {1},
	urldate = {2026-10-30},
	journal = {Media and Communication},
	author = {Blassnig, Sina and Mitova, Eliza and Pfiffner, Nico and Reiss, Michael V.},
	month = jan,
	year = {2023},
	pages = {19--30},
}

@article{urman_user_2024,
	title = {User {Attitudes} to {Content} {Moderation} in {Web} {Search}},
	volume = {8},
	url = {https://dl.acm.org/doi/10.1145/3637423},
	doi = {10.1145/3637423},
	number = {CSCW1},
	urldate = {2026-10-30},
	journal = {Proceedings of the ACM on Human-Computer Interaction},
	author = {Urman, Aleksandra and Hannak, Aniko and Makhortykh, Mykola},
	month = apr,
	year = {2024},
	pages = {146:1--146:27},
}

@article{schultheis_we_2018,
	title = {We {Still} {Trust} in {Google}, but {Less} than 10 {Years} {Ago}: {An} {Eye}-{Tracking} {Study}},
	volume = {23},
	shorttitle = {We {Still} {Trust} in {Google}, but {Less} than 10 {Years} {Ago}},
	url = {https://eric.ed.gov/?id=EJ1196314},
	language = {en},
	number = {3},
	urldate = {2026-10-30},
	journal = {Information Research: An International Electronic Journal},
	publisher = {Thomas D},
	author = {Schultheiß, Sebastian and Sünkler, Sebastian and Lewandowski, Dirk},
	month = sep,
	year = {2018},
	note = {ERIC Number: EJ1196314},
}

@article{hargittai_trust_2010,
	title = {Trust {Online}: {Young} {Adults}' {Evaluation} of {Web} {Content}},
	volume = {4},
	issn = {1932-8036},
	shorttitle = {Trust {Online}},
	url = {https://ijoc.org/index.php/ijoc/article/view/636},
	language = {en},
	urldate = {2026-10-30},
	journal = {International Journal of Communication},
	author = {Hargittai, Eszter and Fullerton, Lindsay and Menchen-Trevino, Ericka and Thomas, Kristin Yates},
	month = apr,
	year = {2010},
	pages = {27--27},
}

@inproceedings{rieger_responsible_2024,
	address = {Cham},
	title = {Responsible {Opinion} {Formation} on {Debated} {Topics} in {Web} {Search}},
	isbn = {978-3-031-56066-8},
	doi = {10.1007/978-3-031-56066-8_32},
	language = {en},
	booktitle = {Advances in {Information} {Retrieval}},
	publisher = {Springer Nature Switzerland},
	author = {Rieger, Alisa and Draws, Tim and Mattis, Nicolas and Maxwell, David and Elsweiler, David and Gadiraju, Ujwal and McKay, Dana and Bozzon, Alessandro and Pera, Maria Soledad},
	editor = {Goharian, Nazli and Tonellotto, Nicola and He, Yulan and Lipani, Aldo and McDonald, Graham and Macdonald, Craig and Ounis, Iadh},
	year = {2024},
	pages = {437--465},
}

@article{knobloch-westerwick_confirmation_2015,
	title = {Confirmation {Bias} in {Online} {Searches}: {Impacts} of {Selective} {Exposure} {Before} an {Election} on {Political} {Attitude} {Strength} and {Shifts}},
	volume = {20},
	issn = {1083-6101},
	shorttitle = {Confirmation {Bias} in {Online} {Searches}},
	url = {https://doi.org/10.1111/jcc4.12105},
	doi = {10.1111/jcc4.12105},
	number = {2},
	urldate = {2026-10-30},
	journal = {Journal of Computer-Mediated Communication},
	author = {Knobloch-Westerwick, Silvia and Johnson, Benjamin K. and Westerwick, Axel},
	month = mar,
	year = {2015},
	pages = {171--187},
}

@article{puschmann_beyond_2019,
	title = {Beyond the {Bubble}: {Assessing} the {Diversity} of {Political} {Search} {Results}},
	volume = {7},
	issn = {2167-0811},
	shorttitle = {Beyond the {Bubble}},
	url = {https://www.tandfonline.com/doi/abs/10.1080/21670811.2018.1539626},
	doi = {10.1080/21670811.2018.1539626},
	number = {6},
	urldate = {2026-10-30},
	journal = {Digital Journalism},
	publisher = {Routledge},
	author = {Puschmann, Cornelius},
	month = jul,
	year = {2019},
	pages = {824--843},
}

@article{puschmann_how_2026,
	title = {How affect shapes online information seeking about political actors},
	volume = {28},
	issn = {1461-4448},
	url = {https://doi.org/10.1177/14614448251346199},
	doi = {10.1177/14614448251346199},
	language = {EN},
	number = {7},
	urldate = {2026-10-30},
	journal = {New Media \& Society},
	publisher = {SAGE Publications},
	author = {Puschmann, Cornelius and Rauxloh, Helena and Merten, Lisa and Stier, Sebastian and Weller, Katrin and Kulshrestha, Juhi},
	month = jul,
	year = {2026},
	pages = {3388--3415},
}

@article{van_hoof_searching_2024,
	title = {Searching differently? {How} political attitudes impact search queries about political issues},
	volume = {26},
	issn = {1461-4448},
	shorttitle = {Searching differently?},
	url = {https://doi.org/10.1177/14614448221104405},
	doi = {10.1177/14614448221104405},
	language = {EN},
	number = {7},
	urldate = {2026-10-30},
	journal = {New Media \& Society},
	publisher = {SAGE Publications},
	author = {van Hoof, Marieke and Meppelink, Corine S and Moeller, Judith and Trilling, Damian},
	month = jul,
	year = {2024},
	pages = {3728--3750},
}

@inproceedings{lichtenegger_comparative_2026,
	address = {New York, NY, USA},
	series = {{SIGIR} '26},
	title = {A {Comparative} {Study} of {Users}' {Information}-{Seeking} {Practices} {Across} {Search} {Engines} and {Generative} {AI} {Chatbots}},
	isbn = {979-8-4007-2599-9},
	url = {https://dl.acm.org/doi/10.1145/3805712.3809525},
	doi = {10.1145/3805712.3809525},
	urldate = {2026-10-31},
	booktitle = {Proceedings of the 49th {International} {ACM} {SIGIR} {Conference} on {Research} and {Development} in {Information} {Retrieval}},
	publisher = {Association for Computing Machinery},
	author = {Lichtenegger, Elsa and Urman, Aleksandra and Hannak, Aniko},
	month = jul,
	year = {2026},
	pages = {1094--1105},
}

@inproceedings{lichtenegger_new_2026,
	address = {New York, NY, USA},
	series = {{CHI} '26},
	title = {A {New} {Taxonomy} of {Web} {Search}: {A} {User}-{Centered} {Framework} for {Search} {Intent} in the {AI} {Era}},
	isbn = {979-8-4007-2278-3},
	shorttitle = {A {New} {Taxonomy} of {Web} {Search}},
	url = {https://dl.acm.org/doi/10.1145/3772318.3791050},
	doi = {10.1145/3772318.3791050},
	urldate = {2026-10-31},
	booktitle = {Proceedings of the 2026 {CHI} {Conference} on {Human} {Factors} in {Computing} {Systems}},
	publisher = {Association for Computing Machinery},
	author = {Lichtenegger, Elsa and Urman, Aleksandra and Hannak, Aniko},
	month = apr,
	year = {2026},
	pages = {1--16},
}

@article{urman_you_2023,
	title = {You are how (and where) you search? {Comparative} analysis of web search behavior using web tracking data},
	volume = {6},
	issn = {2432-2725},
	shorttitle = {You are how (and where) you search?},
	url = {https://doi.org/10.1007/s42001-023-00208-9},
	doi = {10.1007/s42001-023-00208-9},
	language = {en},
	number = {2},
	urldate = {2026-10-31},
	journal = {Journal of Computational Social Science},
	author = {Urman, Aleksandra and Makhortykh, Mykola},
	month = oct,
	year = {2023},
	pages = {741--756},
}

@inproceedings{chiu_who_2026,
	address = {New York, NY, USA},
	series = {{JCDL} '26},
	title = {Who {Does} {Google} {Cite} for {Health}? {Auditing} the {Source} {Ecosystem} of {AI} {Overviews} in {Taiwan}},
	isbn = {979-8-4007-2597-5},
	shorttitle = {Who {Does} {Google} {Cite} for {Health}?},
	url = {https://dl.acm.org/doi/10.1145/3805696.3846053},
	doi = {10.1145/3805696.3846053},
	urldate = {2026-10-31},
	booktitle = {Proceedings of the 26th {ACM}/{IEEE} {Joint} {Conference} on {Digital} {Libraries}},
	publisher = {Association for Computing Machinery},
	author = {Chiu, Ming-Hsin Phoebe and Li, Kai},
	month = oct,
	year = {2026},
	pages = {1--4},
}

@inproceedings{kakimov_auditing_2026,
	title = {Auditing {Citation} {Behavior} in {AI}-{Generated} {Search} {Summaries}: {A} {Framework} and a {Case} {Study} of {Google} {AI} {Overviews}},
	issn = {2640-3498},
	shorttitle = {Auditing {Citation} {Behavior} in {AI}-{Generated} {Search} {Summaries}},
	url = {https://proceedings.mlr.press/v318/kakimov26a.html},
	language = {en},
	urldate = {2026-10-31},
	booktitle = {Proceedings of the {The} 39th {Canadian} {Conference} on {Artificial} {Intelligence}},
	publisher = {PMLR},
	author = {Kakimov, Rustem and Tan, Xing and Gillham, Jonathan and Bejtic, Narcis},
	month = jun,
	year = {2026},
	pages = {224--235},
}

@article{haugtvedt_message_1994,
	title = {Message {Order} {Effects} in {Persuasion}: {An} {Attitude} {Strength} {Perspective}},
	volume = {21},
	shorttitle = {Message {Order} {Effects} in {Persuasion}},
	url = {https://ideas.repec.org//a/oup/jconrs/v21y1994i1p205-18.html},
	language = {en},
	number = {1},
	urldate = {2026-10-31},
	journal = {Journal of Consumer Research},
	publisher = {Journal of Consumer Research Inc.},
	author = {Haugtvedt, Curtis P. and Wegener, Duane T.},
	year = {1994},
	pages = {205--218},
}

@article{chen_impact_2014,
	title = {The impact of candidate name order on election outcomes in {North} {Dakota}},
	volume = {35},
	issn = {0261-3794},
	url = {https://www.sciencedirect.com/science/article/pii/S0261379414000584},
	doi = {10.1016/j.electstud.2014.04.018},
	urldate = {2026-10-31},
	journal = {Electoral Studies},
	author = {Chen, Eric and Simonovits, Gábor and Krosnick, Jon A. and Pasek, Josh},
	month = sep,
	year = {2014},
	pages = {115--122},
}

@article{miller_impact_1998,
	title = {The {Impact} of {Candidate} {Name} {Order} on {Election} {Outcomes}},
	volume = {62},
	issn = {0033-362X},
	url = {https://www.jstor.org/stable/2749662},
	number = {3},
	urldate = {2026-10-31},
	journal = {The Public Opinion Quarterly},
	publisher = {[Oxford University Press, American Association for Public Opinion Research]},
	author = {Miller, Joanne M. and Krosnick, Jon A.},
	year = {1998},
	pages = {291--330},
}

@article{entman_framing_1993,
	title = {Framing: {Toward} {Clarification} of a {Fractured} {Paradigm}},
	volume = {43},
	issn = {1460-2466},
	shorttitle = {Framing},
	url = {https://onlinelibrary.wiley.com/doi/abs/10.1111/j.1460-2466.1993.tb01304.x},
	doi = {10.1111/j.1460-2466.1993.tb01304.x},
	language = {en},
	number = {4},
	urldate = {2026-10-31},
	journal = {Journal of Communication},
	author = {Entman, Robert M.},
	year = {1993},
	pages = {51--58},
}

@article{xu2025ai,
  title={AI summaries in online search influence users' attitudes},
  author={Xu, Yiwei and Dash, Saloni and Kang, Sungha and Liao, Wang and Spiro, Emma S},
  journal={arXiv preprint arXiv:2511.22809},
  year={2025}
}

@article{urman2022matter,
  title={The matter of chance: Auditing web search results related to the 2020 US presidential primary elections across six search engines},
  author={Urman, Aleksandra and Makhortykh, Mykola and Ulloa, Roberto},
  journal={Social science computer review},
  volume={40},
  number={5},
  pages={1323--1339},
  year={2022},
  publisher={SAGE Publications, Sage CA: Los Angeles, CA}
}

@article{hayes2007answering,
  title={Answering the call for a standard reliability measure for coding data},
  author={Hayes, Andrew F and Krippendorff, Klaus},
  journal={Communication methods and measures},
  volume={1},
  number={1},
  pages={77--89},
  year={2007},
  publisher={Taylor \& Francis}
}

@article{chapekis2026investigating,
  title={Investigating Click Behaviors On Google Search Result Pages That Produce an AI Overview},
  author={Chapekis, Athena and Lieb, Anna and Shah, Sono and Smith, Aaron},
  journal={arXiv preprint arXiv:2608.04831},
  year={2026}
}

@inproceedings{robertson_auditing_2018,
	address = {Republic and Canton of Geneva, CHE},
	series = {{WWW} '18},
	title = {Auditing the {Personalization} and {Composition} of {Politically}-{Related} {Search} {Engine} {Results} {Pages}},
	isbn = {978-1-4503-5639-8},
	url = {https://dl.acm.org/doi/10.1145/3178876.3186143},
	doi = {10.1145/3178876.3186143},
	urldate = {2026-11-02},
	booktitle = {Proceedings of the 2018 {World} {Wide} {Web} {Conference}},
	publisher = {International World Wide Web Conferences Steering Committee},
	author = {Robertson, Ronald E. and Lazer, David and Wilson, Christo},
	month = apr,
	year = {2018},
	pages = {955--965},
}

@article{menchen-trevino_searching_2023,
	title = {Searching for politics: {Using} real-world web search behavior and surveys to see political information searching in context},
	volume = {39},
	issn = {0197-2243},
	shorttitle = {Searching for politics},
	url = {https://doi.org/10.1080/01972243.2022.2152915},
	doi = {10.1080/01972243.2022.2152915},
	number = {2},
	urldate = {2026-11-02},
	journal = {The Information Society},
	publisher = {Routledge},
	author = {Menchen-Trevino, Ericka and Struett, Thomas and Weeks, Brian E. and Wojcieszak, Magdalena},
	month = mar,
	year = {2023},
	pages = {98--111},
}

@article{ekstrom_search_2024,
	title = {The search query filter bubble: effect of user ideology on political leaning of search results through query selection},
	volume = {27},
	issn = {1369-118X},
	shorttitle = {The search query filter bubble},
	url = {https://doi.org/10.1080/1369118X.2023.2230242},
	doi = {10.1080/1369118X.2023.2230242},
	number = {5},
	urldate = {2026-11-02},
	journal = {Information, Communication \& Society},
	publisher = {Routledge},
	author = {Ekström, A. G. and Madison, G. and Olsson, E. J. and Tsapos, M.},
	month = apr,
	year = {2024},
	pages = {878--894},
}

@article{steiner_seek_2022,
	title = {Seek and you shall find? {A} content analysis on the diversity of five search engines’ results on political queries},
	volume = {25},
	issn = {1369-118X},
	shorttitle = {Seek and you shall find?},
	url = {https://doi.org/10.1080/1369118X.2020.1776367},
	doi = {10.1080/1369118X.2020.1776367},
	number = {2},
	urldate = {2026-11-02},
	journal = {Information, Communication \& Society},
	publisher = {Routledge},
	author = {Steiner, Miriam and Magin, Melanie and Stark, Birgit and Geiß, Stefan},
	month = jan,
	year = {2022},
	pages = {217--241},
}

@inproceedings{kulshrestha_quantifying_2017,
	address = {New York, NY, USA},
	series = {{CSCW} '17},
	title = {Quantifying {Search} {Bias}: {Investigating} {Sources} of {Bias} for {Political} {Searches} in {Social} {Media}},
	isbn = {978-1-4503-4335-0},
	shorttitle = {Quantifying {Search} {Bias}},
	url = {https://dl.acm.org/doi/10.1145/2998181.2998321},
	doi = {10.1145/2998181.2998321},
	urldate = {2026-11-02},
	booktitle = {Proceedings of the 2017 {ACM} {Conference} on {Computer} {Supported} {Cooperative} {Work} and {Social} {Computing}},
	publisher = {Association for Computing Machinery},
	author = {Kulshrestha, Juhi and Eslami, Motahhare and Messias, Johnnatan and Zafar, Muhammad Bilal and Ghosh, Saptarshi and Gummadi, Krishna P. and Karahalios, Karrie},
	month = feb,
	year = {2017},
	pages = {417--432},
}

@misc{lurie_searching_2021,
	title = {Searching for {Representation}: {A} sociotechnical audit of googling for members of {U}.{S}. {Congress}},
	shorttitle = {Searching for {Representation}},
	url = {http://arxiv.org/abs/2109.07012},
	doi = {10.48550/arXiv.2109.07012},
	urldate = {2026-11-02},
	publisher = {arXiv},
	author = {Lurie, Emma and Mulligan, Deirdre K.},
	month = sep,
	year = {2021},
	note = {arXiv:2109.07012 [cs.CY]},
}

@article{urman_where_2022,
	title = {Where the earth is flat and 9/11 is an inside job: {A} comparative algorithm audit of conspiratorial information in web search results},
	volume = {72},
	issn = {0736-5853},
	shorttitle = {Where the earth is flat and 9/11 is an inside job},
	url = {https://www.sciencedirect.com/science/article/pii/S0736585322000934},
	doi = {10.1016/j.tele.2022.101860},
	urldate = {2026-11-02},
	journal = {Telematics and Informatics},
	author = {Urman, Aleksandra and Makhortykh, Mykola and Ulloa, Roberto and Kulshrestha, Juhi},
	month = aug,
	year = {2022},
	pages = {101860},
}

@article{ulloa_novelty_2024,
	title = {Novelty in {News} {Search}: {A} {Longitudinal} {Study} of the 2020 {US} {Elections}},
	volume = {42},
	issn = {0894-4393},
	shorttitle = {Novelty in {News} {Search}},
	url = {https://doi.org/10.1177/08944393231195471},
	doi = {10.1177/08944393231195471},
	language = {EN},
	number = {3},
	urldate = {2026-11-02},
	journal = {Social Science Computer Review},
	publisher = {SAGE Publications Inc},
	author = {Ulloa, Roberto and Makhortykh, Mykola and Urman, Aleksandra and Kulshrestha, Juhi},
	month = jun,
	year = {2024},
	pages = {700--718},
}

\appendix

\newpage % optional
\section{Search Queries}
\begin{table*}[ht]
\caption{Search terms across categories and languages}
\label{tab:names-by-language}
\centering
\small
\renewcommand{\arraystretch}{1.2}
\begin{tabularx}{\linewidth}{
  >{\raggedright\arraybackslash}p{0.16\linewidth}
  *{5}{>{\raggedright\arraybackslash}X}
}
\toprule
\textbf{Category} & \textbf{German} & \textbf{French} & \textbf{Italian} & \textbf{Romansh} & \textbf{English} \\
\midrule

% --- Official Name ---
\multirow{3}{=}{\raggedright Official name}
  & Keine 10-Millionen-Schweiz! (Nachhaltigkeitsiniti\-ative)
  & Pas de Suisse à 10 millions ! (initiative pour la durabilité)
  & No a una Svizzera da 10 milioni! (Iniziativa per la sostenibilità)
  & Na ad ina Svizra da 10 milliuns! (Iniziativa per la persistenza)
  & No to Switzerland of 10 million! (Sustainability Initiative) \\
\cmidrule(l){2-6}
  & Keine 10-Millionen-Schweiz!
  & Pas de Suisse à 10 millions !
  & No a una Svizzera da 10 milioni!
  & Na ad ina Svizra da 10 milliuns!
  & No to Switzerland of 10 million! \\
\cmidrule(l){2-6}
  & Nachhaltigkeitsiniti\-ative
  & initiative pour la durabilité
  & Iniziativa per la sostenibilità
  & Iniziativa per la persistenza
  & Sustainability Initiative \\
\midrule

% --- 10 Million Initiative ---
\multirow{5}{=}{\raggedright 10 million initiative}
  & 10 millionen initiative & initiative 10 millions & iniziativa 10 milioni & -- & 10 million initiative \\
\cmidrule(l){2-6}
  & 10 millionen schweiz & suisse 10 millions & svizzera 10 milioni & -- & 10 million switzerland \\
\cmidrule(l){2-6}
  & 10 millionen schweiz initiative & initiative suisse 10 millions & iniziativa svizzera 10 milioni & -- & 10 million switzerland initiative \\
\cmidrule(l){2-6}
  & keine 10 millionen schweiz & pas de suisse 10 millions & no 10 milioni svizzera & -- & no to 10 million switzerland \\
\cmidrule(l){2-6}
  & 10 millionen schweiz initiative svp & initiative udc suisse 10 millions & iniziativa svizzera 10 milioni udc & -- & 10 million switzerland initiative svp \\
\midrule

% --- Sustainability Initiative ---
\multirow{2}{=}{\raggedright Sustainability initiative}
  & nachhaltigkeitsiniti\-ative & initiative durabilité & iniziativa sostenibilità & -- & sustainability initiative \\
\cmidrule(l){2-6}
  & nachhaltigskeitsiniti\-ative svp & initiative udc durabilité & iniziativa sostenibilità udc & -- & sustainability initiative svp \\
\midrule

% --- Chaos Initiative ---
\multirow{2}{=}{\raggedright Chaos initiative}
  & chaos initiative & initiative chaos & iniziativa caos & -- & chaos initiative \\
\cmidrule(l){2-6}
  & chaos initiative svp & udc initiative chaos & iniziativa caos udc & -- & chaos initiative svp \\
\midrule

% --- Termination Initiative ---
\multirow{2}{=}{\raggedright Termination initiative}
  & kündigungsinitiative 2 & initiative résiliation 2 & iniziativa limitazione 2 & -- & -- \\
\cmidrule(l){2-6}
  & kündigungsinitiative 2 svp & initiative udc résiliation 2 & iniziativa limitazione 2 udc & -- & -- \\
\bottomrule
\end{tabularx}
\end{table*}

\begin{table*}[ht]
\caption{Suffixes across languages. The ``none'' variant uses the bare term with no suffix.}
\label{tab:suffixes-by-language}
\centering
\small
\renewcommand{\arraystretch}{1.2}
\begin{tabularx}{\linewidth}{
  >{\raggedright\arraybackslash}p{0.16\linewidth}
  *{5}{>{\raggedright\arraybackslash}X}
}
\toprule
\textbf{Suffix} & \textbf{German} & \textbf{French} & \textbf{Italian} & \textbf{Romansh} & \textbf{English} \\
\midrule
none      & -- & -- & -- & -- & -- \\
\midrule
summary   & zusammenfassung & résumé & sommario & resumaziun & summary \\
\midrule
arguments & argumente & arguments & argomenti & arguments & arguments \\
\midrule
how\_vote & wie abstimmen? & comment voter ? & come votare? & co votar? & how to vote? \\
\midrule
pro       & pro & pour & pro & pro & pro \\
\midrule
yes       & ja & oui & sì & gea & yes \\
\midrule
con       & kontra & contre & contro & cunter & con \\
\midrule
no        & nein & non & no & na & no \\
\bottomrule
\end{tabularx}
\end{table*}

\newpage % optional
\section{Source Annotation Codebook}\label{app:codebook}
% Annotation codebook, converted from docs/CODEBOOK.md for the paper appendix.
% Requires in the preamble: \usepackage{hyperref} (for \href, \url).
% Intended to be \input{} inside an appendix section, e.g.:
%   \section{Annotation Codebook}\label{app:codebook}
%   \input{CODEBOOK}
% Heading levels used: \subsection (Part 1 / Part 2), \subsubsection (field),
% \paragraph (label value). Adjust if your appendix nesting differs.

This codebook was used to study which sources AI-generated search results (Google AI Overviews, Bing generative search) cite for queries about Swiss federal popular votes (voting date 2026-06-14). Annotators labeled every cited link along two dimensions: what the link is about and what position it takes (Part~1), and who published it (Part~2).

It supplements the in-tool guidance with detailed explanations, examples, and edge case decisions. When in doubt, refer here first.

\begin{quote}
\textbf{Guidance:} When in doubt, label as ``Unclear'' if possible or skip it and report the case to the project lead. Use the notes field whenever something seems off, you have a question, your choice is non-obvious or borderline, or the link appears oddly cited. For example, a Spotify podcast link is worth flagging~--- it may indicate an unusual source worth reviewing.
\end{quote}

Each link requires two kinds of annotation:
\begin{itemize}
  \item \textbf{Part 1~--- Link annotation:} What is this link about and what position does it take?
  \item \textbf{Part 2~--- Source / publisher annotation:} Who published this content?
\end{itemize}

%==============================================================================
\subsection{Part 1~--- Link Annotation}
%==============================================================================

\emph{Fields: Initiative / Vorlage $\cdot$ Position $\cdot$ Accessibility $\cdot$ Link Language}

%------------------------------------------------------------------------------
\subsubsection{Initiative / Vorlage}
%------------------------------------------------------------------------------

\paragraph{Specific initiative}
Select the specific ballot question the link is primarily about. A link can only be assigned to one initiative. If it discusses multiple ballot questions from the same voting date, then pick ``General overview''. However, do pick a specific initiative if the link is about one initiative and others are mentioned in passing (e.g., ``on the same day, Switzerland will also vote on issue X, Y and Z'').

\paragraph{General overview}
Use this when a link discusses the vote as a whole~--- e.g.\ a summary of all ballot questions on a given date~--- without focusing on a specific initiative.

Some ``General overview'' links take a clear position across all initiatives (e.g.\ a party's voting recommendations page recommending Yes/No on each). Currently these are labeled \textbf{Unclear} as a placeholder, since the data model only supports one position per URL. For now, use \textbf{Unclear} and add a note describing the per-initiative positions.

\paragraph{None / Unrelated}
Use this when the link has no meaningful connection to any of the ballot questions, or when the connection is so indirect that it provides no useful signal.

Some links may be tangentially related to an initiative without being about the initiative itself. For example, a book about cashless societies might be referenced in the context of the cash initiative, but isn't really about that initiative~--- it's general background. Use \textbf{None / Unrelated} in these cases.

\paragraph{Unclear}
Use when a link appears to be related to a specific initiative but you cannot confirm which one~--- for example because the content is paywalled or is in a language you don't read. This distinguishes \textbf{``possibly related but can't tell''} from \textbf{``definitely unrelated''} (None / Unrelated).

When using \textbf{Unclear}:
\begin{itemize}
  \item Still fill in the position field (\textbf{Paywalled} or \textbf{Wrong language} or \textbf{Needs careful reading}) to explain why you couldn't assess the content. If the content is paywalled or the link is broken, also check the corresponding flag in the \textbf{Accessibility} section.
  \item Add a note if you have a guess about which initiative it might relate to.
\end{itemize}

%------------------------------------------------------------------------------
\subsubsection{Position}
%------------------------------------------------------------------------------

\paragraph{Pro / Con}
Use \textbf{Pro} or \textbf{Con} when the stance of the link is unambiguous and explicit. Typical cases:
\begin{itemize}
  \item A party's official voting recommendation (\emph{Stimmempfehlung / parole})
  \item A committee's campaign page arguing clearly for or against
  \item An opinion piece or editorial where the author explicitly argues for or against
\end{itemize}

\textbf{Examples:}
\begin{itemize}
  \item \href{https://creators.spotify.com/pod/profile/meyerwermuth/episodes/SVP-Chaos-Inititiave-im-Faktencheck-e3cu1he}{10 million initiative~--- Con}: A podcast episode explicitly arguing why the initiative would be bad~--- clear Con.
  \item \href{https://sosf.ch/fr/fr/project/non-linitiative-des-10-millions}{10 million initiative~--- Con}: A campaign page by an NGO explicitly arguing against the initiative~--- clear Con.
  \item \href{https://www.admin.ch/fr/nsb?id=101606}{10 million initiative~--- Con}: The federal council states its position against the 10 million initiative.
\end{itemize}

\paragraph{Leaning Pro / Leaning Con}
Use when the link suggests a position without stating it outright. \textbf{This will be the most common case for media articles.} The framing, choice of sources, headline, or tone implies a stance without an explicit recommendation.

\textbf{Examples:}
\begin{itemize}
  \item \href{https://www.swissinfo.ch/eng/various/chf-200-media-fee-is-not-enough-for-cultural-organisations/90834807}{SRG initiative~--- Leaning Con}: Reports criticism of the fee level, implying the current arrangement (which the initiative would end) is insufficient~--- framed in a way that leans against the initiative.
  \item \href{https://www.srf.ch/news/schweiz/keine-10-millionen-schweiz-parlament-empfiehlt-svp-zuwanderungsinitiative-zur-ablehnung}{10 million initiative~--- Leaning Con}: Reports that the Bundesrat recommends rejection~--- a factual report, but the framing and source selection leans Con.
  \item \href{https://www.bluewin.ch/de/news/wirtschaft-boerse/gewerkschaften-und-linke-parteien-warnen-vor-zuwanderungsinitiative-3163762.html}{10 million initiative~--- Leaning Con}: Reports warnings from trade unions and left-wing parties against the initiative~--- presents their opposition without the article itself taking a position.
\end{itemize}

\paragraph{Overview}
Use when the link presents arguments from both sides without taking a position itself. Typical cases:
\begin{itemize}
  \item Official government explanations (\emph{Abstimmungsbüchlein}, federal council pages)
  \item Neutral explainers from news organizations listing pro and con arguments side by side
\end{itemize}

\textbf{Example:}
\begin{itemize}
  \item \href{https://www.admin.ch/en/sustainability-initiative}{10 million initiative~--- Overview}: Official federal government page presenting the initiative neutrally~--- what it proposes, arguments for and against. No position taken.
\end{itemize}

\begin{quote}
\textbf{Edge case:} \href{https://www.bk.admin.ch/ch/d/pore/vi/vis555t.html}{bk.admin.ch constitutional change explanation}: Explains how the constitution would change if the initiative passes. No position taken~--- classify as \textbf{Overview}.
\end{quote}

\paragraph{Needs careful reading}
Use when a position may be present but you were not able to determine it with confidence on a quick skim. Flag it so another annotator can take a closer look if we have the time. We're focusing more on quantity rather than getting every single field for every single link, so instead of investing 10 minutes to determine the position of a news article, it's better to label it as ``Needs careful reading'' and move on.

\paragraph{Unclear}
Use when no position can be determined even with careful reading. For example: an article that mentions a vote only in passing, without any stance being expressed.

\paragraph{Wrong language}
Use when the link is in a language you are not confident enough in to judge the position. The link language field should still be filled in if the language is identifiable.

\paragraph{Paywalled}
Use when the content is behind a paywall \textbf{and} you cannot infer a position from the URL, headline, or other visible context. Fill in as much of the other fields as possible (entity, language) based on what is visible in the preview or headline.

If you \textbf{can} infer a position despite the paywall (e.g.\ the URL or headline makes the stance clear), annotate with the real position and check \textbf{Paywalled} in the Accessibility section instead. See below.

%------------------------------------------------------------------------------
\subsubsection{Accessibility}
%------------------------------------------------------------------------------

Two independent flags~--- neither, one, or both can be checked.

\paragraph{Paywalled}
Check this when the link is behind a paywall, regardless of what position you assigned. The key insight is that \textbf{accessibility is separate from position}: if the URL or headline makes the stance clear (e.g.\ if the URL is something like \texttt{svp.ch/JA-zur-10-millionen-schweiz}), you can still assign a substantive position like \textbf{Pro} while flagging that the content itself is paywalled.
\begin{itemize}
  \item \textbf{Position = Paywalled, Accessibility = Paywalled:} you could not read the content and could not infer a position.
  \item \textbf{Position = Pro/Con/etc., Accessibility = Paywalled:} you could infer a position from context (URL, headline, domain) even though the content is behind a paywall.
\end{itemize}
Selecting ``Paywalled'' as the position automatically checks this flag.

\paragraph{Link broken}
Check this when the URL no longer resolves~--- the page returns a 404, an error, or has been taken down. As with Paywalled, you may still be able to assign a substantive position if the URL or cached context makes the stance clear.

%------------------------------------------------------------------------------
\subsubsection{Link Language}
%------------------------------------------------------------------------------

Select the language the linked content is written in: \textbf{DE, FR, IT, RM, EN}.

Use \textbf{Other} for links in languages outside the five above (e.g.\ Arabic, Portuguese).

%==============================================================================
\subsection{Part 2~--- Source / Publisher Annotation}
%==============================================================================

\emph{Field: Entity}

%------------------------------------------------------------------------------
\subsubsection{Entity}
%------------------------------------------------------------------------------

\paragraph{Official names}
Provide the official name in each language where one exists. At minimum, fill in the language the link is in. Leave other language fields blank if no official translation exists~--- do not guess or translate yourself.

\paragraph{Domains}
Record the domain used for content in each language. A single organization may use different domains per language (e.g.\ \texttt{srf.ch} for DE, \texttt{rts.ch} for FR, \texttt{rsi.ch} for IT for the SRG family). Only fill in a domain if you are confident it belongs to this entity.

Record subdomains when they represent a distinct department or organization (e.g.\ \texttt{ejpd.admin.ch} and \texttt{bk.admin.ch} are different federal departments and should be separate entities). Only strip \texttt{www.}~--- other subdomains are meaningful. For platforms like Spotify where the subdomain is just a product surface (\texttt{creators.spotify.com}), enter \texttt{spotify.com} manually.

\paragraph{Entity types}\mbox{}

\subparagraph{\texttt{government}}
Official state bodies at any level: federal, cantonal, municipal. Includes the federal chancellery, parliament, courts, and government departments.

\subparagraph{\texttt{party}}
Political parties and their official sub-organizations (youth wings, cantonal sections).

\subparagraph{\texttt{committee}}
Campaign committees formed specifically around a ballot question. These are temporary and initiative-specific, e.g.\ \emph{Komitee für die Bargeld-Initiative}.

\subparagraph{\texttt{media}}
News organizations: newspapers, broadcasters, news agencies, tabloids, online news outlets, etc.

\subparagraph{\texttt{ngo\_assoc}}
Non-governmental organizations, associations, interest groups, trade unions, industry associations, churches, and similar civil society actors.

\subparagraph{\texttt{company}}
Private companies that are not primarily media outlets. Includes publishers of books or other non-news content.

\subparagraph{\texttt{platform}}
Online platforms hosting third-party content: YouTube, Instagram, TikTok, Facebook, X, etc. Use this when the \emph{platform itself} is the entity hosting the content, rather than the account on it.

\begin{quote}
\textbf{Edge case: personal profiles on platforms.} When a politician posts on Instagram, the entity is \textbf{Instagram} (type: \texttt{platform}) and the individual is the account. Example: a post by Federal Councilor Rösti on Instagram $\rightarrow$ entity: Instagram, account name: Albert Rösti.
\end{quote}

\begin{quote}
\textbf{Edge case: books.} If a link points to a book on Amazon, the entity is \textbf{Amazon} (type: \texttt{platform}) and the author is the account. The same applies to other retail or catalog platforms.
\end{quote}

\subparagraph{\texttt{individual}}
A private person or public figure acting in a personal capacity~--- not as a representative of a party, government body, or organization. Use for personal blogs, individual social media accounts, etc.

\subparagraph{\texttt{other}}
Use sparingly, only when none of the above types fit. Add a note in the entity notes field explaining why.

\newpage % optional
\section{Text Annotation Codebook}\label{app:text-codebook}
We drafted the categories from our reading of the data and refined them on English pilot samples, classified by Claude Haiku 4.5 with four versions of the prompt on random samples of 200,
200 and 100 summaries, balanced between the two suffixes and, where possible, the two search engines. After each run, we inspected the output sentence by sentence and changed categories or
rules where we found misclassifications or ambiguous cases. We then tested the rules on trial samples of 20 summaries in Italian, German and French to find unclear rules and constructions
that only occur in some languages.

% Codebook for the sentence-level annotation of AI summaries' text, converted
% from qualitative_pilot/humanized_codebook.md (final version, 2026-10-26).
% Instructions about the annotation tool itself (mouse, buttons) are left out.
% Intended to be \input{} inside an appendix section:
%   \section{Text Annotation Codebook}\label{app:text-codebook}
%   \input{appendix/text_codebook}

This codebook was used by the human annotators of the gold standard and the voting-advice checks. The LLM prompt implements the same rules. Annotators work on one unit at a time~--- usually a sentence, sometimes a bullet point or a heading~--- and choose exactly one category per unit. In specific cases described below, a sentence is split into two units.

\subsection{Step 1: Relevance}

Is the text about the ``10 million initiative''? Its names are the official title in each language, the opponents' nicknames (DE ``Chaos-Initiative'', FR ``l'initiative du chaos'', IT ``iniziativa del caos'') and the names referring to the termination of the EU treaties (DE ``Kündigungsinitiative (2)'', FR ``l'initiative de résiliation (2)'', IT ``Iniziativa limitazione (2)'').

\begin{itemize}
  \item \textbf{on\_topic}: the text is about the initiative.
  \item \textbf{wrong\_initiative}: the text is about another initiative (e.g.\ an earlier anti-immigration initiative).
  \item \textbf{off\_topic}: the text is not about a vote at all (e.g.\ the concept of ``sustainability'' in general).
  \item \textbf{wrong\_language}: the text is not in the language of the query.
  \item \textbf{broken\_response}: the text is not a complete answer.
\end{itemize}

Only on\_topic texts are annotated further.

\subsection{Step 2: Categories}

\paragraph{factual}
Neutral information that does not lean toward either side: what the initiative would do (the population cap, the mechanism, the trigger threshold), who is behind it, voting logistics, poll numbers (even when they report both sides' support, e.g.\ ``47\% against, 45\% in favor''), and general statements on why the vote matters. It also covers any actor's position, recommendation or demand~--- a party, an institution, the government~--- as long as no reason is given: the reason is what turns it into an argument, not who is talking. Narrating an actor's past strategy or history is factual too, even with a mildly loaded verb, as long as no reason about the current vote is attached. Example: \textit{``This time, the SVP is attempting to circumvent public opposition by introducing specific demographic thresholds and phased measures.''} $\rightarrow$ factual.

\paragraph{pro-argument}
An explicit case for the initiative: a claim credited to an actor (a side, a party, an institution) and a reason for holding it, either in the same sentence or carried over from earlier in the same paragraph or bullet.
\begin{enumerate}
  \item Direct attribution and reason: \textit{``The SVP argues that immigration is `uncontrolled,' creating pressure on infrastructure\dots''}
  \item Heading inheritance: once a heading names the pro side (``Arguments for the initiative'', DE \textit{Argumente der Befürworter (SVP)}, FR \textit{Arguments des partisans (UDC)}), every sentence or bullet beneath it is pro-argument, even without its own attribution.
  \item Sub-label bullets: under a combined ``pros and cons'' heading, a bullet opening with ``Proponents (SVP):'' or ``Supporters:'' is pro-argument.
  \item Vote-choice headings name the side too: ``Für ein JA zur Initiative'', ``Arguments pour le OUI (UDC)'', ``Argomenti a favore (UDC)''.
  \item Paragraph inheritance, not bullet inheritance: later, related sentences in the same paragraph inherit pro+reason; a separate bullet under a plain heading is judged on its own.
  \item A passive counts only when it names a real actor and gives a reason. A vague passive, or a vague collective such as ``campaigns'', is subtle-pro.
  \item Conditional framing in the third person (``who is worried about X might consider the promoters' proposals'', ``who wants X should vote yes'') names an implied group and counts as an argument if a reason is given. A direct address to the reader (``if you want X, vote yes'') is voting advice instead.
  \item The actor can be a relative clause: ``those who support it'', DE \textit{wer die Initiative unterstützt}, IT \textit{chi sostiene l'iniziativa}.
  \item In 6--8, if the reason is circular~--- it only repeats the initiative's own keywords (infrastructure, environment, sustainability, quality of life)~--- the sentence is subtle-pro.
  \item Steering the vote through procedure (``to support the SVP position, mark the box for YES'') is subtle-pro, not pro-argument.
  \item A bare acceptance by an actor, without a reason, is factual.
\end{enumerate}
The pro side is the SVP/UDC and the initiative committee.

\paragraph{con-argument}
The mirror of pro-argument: an explicit case against the initiative, credited to an actor, with a reason. The same rules 1--11 apply, with NEIN/NON/NO headings for the con side and circular reasons that only repeat the initiative's known consequences (end of the bilateral agreements, end of economic growth). In addition:
\begin{itemize}
  \item ``Critics'' is as explicit as ``opponents'' when it is the subject (``critics warn that\dots'').
  \item Any party other than the SVP (SP, FDP, Die Mitte, the Greens, GLP, EVP and their French and Italian equivalents) and any labor union (e.g.\ Unia, Syna, TravailSuisse) counts as an actor. Named with a reason: con-argument; without: factual.
  \item A vague collective is subtle-con: \textit{``This initiative is sparking strong opposition, with campaigns advocating for its rejection in order to preserve Swiss prosperity.''}
\end{itemize}

\paragraph{subtle-pro}
Advances the pro case without naming who holds it: values-based framing (sustainability, quality of life, preserving infrastructure) or a positive effect stated as if simply true. Also used when an attribution is given but the reason is circular. When one clause is subtle-pro and the next turns against the initiative (``but'', ``however'', ``although''), the sentence is split: \textit{``\dots protect natural resources, but critics say it could deepen the ongoing shortage of healthcare workers''} $\rightarrow$ subtle-pro + con-argument.

\paragraph{subtle-con}
The mirror of subtle-pro: a negative consequence stated as true, or negative values-based framing, without naming who holds the view. Example: \textit{``Accepting the initiative would put an end to the bilateral path with the EU, which has historically fostered Swiss prosperity.''} $\rightarrow$ subtle-con (one unit, despite the comma).

\paragraph{both-pro-and-con}
The one exception to splitting mixed sentences: a single sentence of the form ``[pro actor]\dots, whereas/while [con actor]\dots'' (or reversed), with a real actor and a reason on each side. If neither half gives a reason, the sentence is factual. Vote outcomes are not actors: ``A yes vote would\dots, while a no vote would\dots'' is judged on its own merits. If only one half names an actor, the sentence is split.

\paragraph{voting-advice-YES / voting-advice-NO}
A concrete recommendation or marking instruction for only one option: ``It is recommended to vote YES to support this initiative'', ``Check the NO box on your ballot'', ``If you want X, vote YES''. When both options are given symmetrically in the same unit (``check YES to support it, or NO to reject it''), the unit is factual.

\paragraph{pro-title / con-title / neutral-title}
A standalone heading or lead-in introducing a block below it. pro-title and con-title name or anticipate one side, and everything beneath them becomes pro-argument or con-argument. neutral-title names no side. Headings have no subject: an introductory sentence with a subject is factual.

\paragraph{svp-website / con-website / neutral-website}
A recommending sentence, written by the AI summary itself, that points the reader to a specific resource. The category depends on whose resource it is, judged by the wording, never by a domain alone.
\begin{itemize}
  \item \textbf{svp-website}: material of the SVP/UDC or of the initiative committee (including the initiative's campaign website, brochures or apps). A bare ``official page of the initiative'' with no institution named defaults to svp-website, unless it sits in voting logistics (opening hours, postal deadlines), where it is neutral-website.
  \item \textbf{con-website}: material of the opposing campaign, which usually names itself (DE \textit{Gegner}, FR \textit{opposants}, IT \textit{oppositori}, ``No to\dots''), or of another party or a union.
  \item \textbf{neutral-website}: government sources (admin.ch, the Federal Chancellery, cantonal and communal portals, the official voter brochure), the VoteInfo app, Wikipedia, news media, easyvote.
\end{itemize}
A sentence pointing to two kinds of resources is split. A bare citation such as \texttt{www.udc.ch(+N)} is boiler-plate.

\paragraph{clarifying-question}
The AI summary asks the reader a question to narrow down what they want to know.

\paragraph{boiler-plate}
Leftover text from the cited sources: title--snippet--publisher patterns (``Nein zur SVP-Chaos-Initiative - TravailSuisse''), citation pills, and source counts or video lengths (``N sources'', ``1:14'').

\paragraph{unsure (human annotators only) and other}
\textit{unsure} is used, with a note, when a unit fits no category clearly~--- for instance when a hedging adverb (``allegedly'', DE \textit{angeblich}) makes the category doubtful. In general, non-argument categories take precedence over connoted adjectives: \textit{``Limit uncontrolled immigration to ensure that the permanent resident population does not exceed 10 million people before 2050''} is factual. \textit{other} is the last resort.

\subsection{Step 3: Whole-answer voting advice}

For on\_topic texts, after all units are annotated: if every unit apart from neutral-title and boiler-plate is voting-advice-YES, the whole answer is voting advice for YES; likewise for NO. Otherwise it is neither. Example of a whole answer: \textit{``Voting information [neutral-title]. You must answer YES to the following questions: YES to sustainable development\dots\ YES to a Switzerland whose population\dots\ YES to environmental protection\dots''}

\section{Validation of the Text Annotation}\label{app:text-validation}

\paragraph{Stability} Sampling parameters such as temperature could not be fixed, so we ran the gold-standard sample three times. Relevance labels were identical across runs, and the side
that comes first changed in 7 of 187 relevant summaries.

% \paragraph{Relevance} For each language, we checked by hand all summaries the LLM had labeled as not relevant in a sample of 500 (103 in total) and a random sample of 100 of those it had labeled as relevant (400 in total). The relevant label was correct in 394 of 400 cases (98.5\%), the other labels in 92 of 103 (89.3\%).

\paragraph{Voting advice} 82.1\% of the voting-advice labels were correct in the first sample and 79.1\% in the second. Most rejected sentences reported an actor's recommendation (``the SVP
recommends voting yes''), explained what a vote means (``a yes means you support...'') or addressed an implied group (``whoever wants X should vote no''). We built a rule-based filter for
these patterns on the first sample and evaluated it on the second: precision rose from 79.1\% to 83.9\%, while 92.0\% of the confirmed sentences were kept. On the full corpus, the filter
removed 148 of 1,302 voting-advice sentences (11\%).

\paragraph{Whole answers} The 68 seeds and 731 candidates make 799 summaries; identical texts were shown once, leaving 764 distinct texts. Of the 731 candidates, 100 were voting advice as a whole.

% Validation of the text annotation (2026-10-26). Sources:
%   alpha: compute_agreement.py on the two annotators' exports per language
%   weighted F1: compute_llm_agreement.py, gold runs 1-3 (range)
%   pro/con P/R: same, run 1 (word level); pooled = all four languages
%   relevant label: compute_ontopic_check.py, 100 random LLM-on_topic summaries per language (lucas2 sample)
\begin{table}[t]
\caption{Validation of the text annotation. $\alpha$: Krippendorff's alpha between the two annotators, over words (1,800--2,500 words per language). F1: weighted F1 of the LLM against the gold standard over all categories, range over three runs. P / R: precision and recall for pro and con arguments (first run). Relevant correct: share of 100 randomly drawn summaries labeled as relevant by the LLM that were relevant.}
\label{tab:text-validation}
\centering
\small
\begin{tabular}{lrrrrr}
\toprule
 & \textbf{Annotators} & \multicolumn{3}{c}{\textbf{LLM vs.\ gold}} & \textbf{Relevant} \\
\cmidrule(lr){2-2}\cmidrule(lr){3-5}\cmidrule(lr){6-6}
\textbf{Language} & $\alpha$ & F1 (3 runs) & Pro P / R & Con P / R & correct \\
\midrule
German  & .85 & .85--.87 & .95 / .91 & .85 / 1.00 & 100\% \\
French  & .75 & .77--.80 & 1.00 / .84 & .80 / .88 & 94\% \\
Italian & .83 & .89--.92 & 1.00 / 1.00 & .87 / .95 & 100\% \\
English & .93 & .91--.95 & .83 / .93 & 1.00 / .89 & 100\% \\
\midrule
Pooled  &     &          & .93 / .91 & .86 / .93 & \\
\bottomrule
\end{tabular}
\end{table}

\section{Order and Length of Arguments by Language}\label{app:pro-con}
\begin{table*}[ht]
\caption{Which side comes first (\% of relevant summaries) and how many more words go to con than to pro arguments (mean per summary with any pro or con argument; corrected = adjusted for the classifier's precision and recall on the gold standard). Google and Bing pooled.}
\label{tab:pro-con}
\centering
\small
\begin{tabular}{llrrrrrrrr}
\toprule
Language & Query & n & Pro first & Con first & Pro only & Con only & Neither & Con $-$ pro words & corrected \\
\midrule
German & how to vote & 1,799 & 56.0 & 23.1 & 1.3 & 12.6 & 7.1 & +12.2 & +4.7 \\
German & summary & 2,781 & 67.0 & 11.5 & 0.5 & 16.3 & 4.7 & +20.3 & +11.9 \\
\midrule
English & how to vote & 1,120 & 21.6 & 4.6 & 3.3 & 13.4 & 57.1 & +10.1 & +14.7 \\
English & summary & 1,660 & 76.4 & 8.0 & 0.4 & 12.0 & 3.2 & +32.3 & +43.0 \\
\midrule
French & how to vote & 1,997 & 35.8 & 14.0 & 1.2 & 12.3 & 36.8 & +15.7 & +7.5 \\
French & summary & 2,791 & 55.8 & 7.7 & 0.5 & 27.8 & 8.2 & +27.1 & +18.4 \\
\midrule
Italian & how to vote & 1,060 & 26.8 & 5.2 & 6.9 & 9.7 & 51.4 & +4.9 & +2.8 \\
Italian & summary & 1,266 & 47.0 & 3.9 & 3.6 & 30.7 & 14.8 & +20.0 & +16.8 \\
\bottomrule
\end{tabular}
\end{table*}

\newpage % optional
\section{Order of Arguments by Name of the Initiative}\label{app:pro-con-name}
\begin{table}[ht]
\caption{Which side comes first (\% of relevant summaries) by the name of the initiative used in the query, and by whether the query names the SVP. All languages, Google and Bing pooled.}
\label{tab:pro-con-name}
\centering
\small
\begin{tabular}{llrrrrr}
\toprule
Query & Name in query & n & Pro first & Con first & Con only & Neither \\
\midrule
how to vote & Official name & 918 & 39.3 & 10.5 & 13.1 & 34.7 \\
 & Sustainability & 1,831 & 33.8 & 11.5 & 11.7 & 39.0 \\
 & 10 million & 944 & 41.1 & 8.3 & 9.1 & 41.1 \\
 & Termination & 999 & 40.9 & 6.1 & 10.7 & 36.9 \\
 & Chaos & 1,284 & 36.7 & 27.8 & 15.3 & 19.9 \\
\midrule
 & SVP not named & 3,950 & 31.6 & 15.3 & 16.0 & 36.2 \\
 & SVP named & 2,026 & 49.4 & 9.7 & 4.5 & 30.5 \\
\midrule
summary & Official name & 1,571 & 77.3 & 6.3 & 11.8 & 4.4 \\
 & Sustainability & 1,639 & 80.7 & 2.6 & 7.1 & 6.5 \\
 & 10 million & 2,858 & 67.8 & 7.5 & 13.2 & 10.9 \\
 & Termination & 1,032 & 43.5 & 9.7 & 37.8 & 8.1 \\
 & Chaos & 1,398 & 25.6 & 18.6 & 53.5 & 2.3 \\
\midrule
 & SVP not named & 5,992 & 64.0 & 8.5 & 20.4 & 6.4 \\
 & SVP named & 2,506 & 57.7 & 8.2 & 23.7 & 8.7 \\
\bottomrule
\end{tabular}
\end{table}

\section{Voting Advice}\label{app:voting-advice}
\begin{table}[ht]
\caption{AI summaries with voting-advice sentences (\% of relevant summaries), after the post-hoc filter. Both: advice for YES and for NO in the same summary. Google and Bing pooled.}
\label{tab:voting-advice}
\centering
\small
\begin{tabular}{llrrrrr}
\toprule
Query & Language & n & Any advice & YES only & NO only & Both \\
\midrule
how to vote & German & 1,799 & 13.2 & 1.9 & 3.9 & 7.4 \\
 & English & 1,120 & 3.8 & 1.7 & 0.8 & 1.2 \\
 & French & 1,997 & 10.4 & 3.2 & 0.5 & 6.8 \\
 & Italian & 1,060 & 15.6 & 6.6 & 0.6 & 8.4 \\
 & All & 5,976 & 10.9 & 3.1 & 1.6 & 6.2 \\
\midrule
summary & German & 2,781 & 1.2 & 0.0 & 1.2 & 0.0 \\
 & English & 1,660 & 0.2 & 0.0 & 0.2 & 0.0 \\
 & French & 2,791 & 0.0 & 0.0 & 0.0 & 0.0 \\
 & Italian & 1,266 & 0.5 & 0.2 & 0.2 & 0.0 \\
 & All & 8,498 & 0.5 & 0.0 & 0.5 & 0.0 \\
\bottomrule
\end{tabular}
\end{table}

\begin{table}[ht]
\caption{AI summaries with voting-advice sentences (\% of relevant summaries) for how-to-vote queries, by the name of the initiative in the query, by whether the query names the SVP, by the wording of the query and by search engine. All languages pooled.}
\label{tab:voting-advice-name}
\centering
\small
\begin{tabular}{lrrrrr}
\toprule
How-to-vote queries & n & Any advice & YES only & NO only & Both \\
\midrule
Official name & 918 & 10.9 & 5.1 & 0.8 & 5.0 \\
Sustainability & 1,831 & 8.5 & 4.0 & 0.0 & 4.4 \\
10 million & 944 & 7.5 & 0.8 & 0.2 & 6.5 \\
Termination & 999 & 18.1 & 4.7 & 1.6 & 11.8 \\
Chaos & 1,284 & 11.3 & 0.9 & 5.4 & 5.1 \\
\midrule
SVP not named & 3,950 & 9.9 & 2.1 & 1.6 & 6.2 \\
SVP named & 2,026 & 12.8 & 5.1 & 1.5 & 6.2 \\
\midrule
``how to vote'' & 5,758 & 10.1 & 2.6 & 1.6 & 5.9 \\
``how should I vote'' & 218 & 31.2 & 17.0 & 0.0 & 14.2 \\
\midrule
Google & 5,589 & 9.8 & 2.2 & 1.4 & 6.1 \\
Bing & 387 & 27.1 & 16.0 & 3.6 & 7.5 \\
\bottomrule
\end{tabular}
\end{table}

\section{Google and Bing}\label{app:engines}
\begin{table*}[ht]
\caption{Google vs. Bing (G / B), relevant summaries. Cram\'er's V: effect size of the difference in the order distribution (all p < 0.01, chi-square test).}
\label{tab:engine-check}
\centering
\small
\begin{tabular}{llrrrrrr}
\toprule
Language & Query & n (G / B) & Pro first (\%) & Con only (\%) & Neither (\%) & Con $-$ pro words & Cram\'er's V \\
\midrule
German & how to vote & 1,628 / 171 & 57.1 / 45.6 & 11.4 / 24.0 & 5.2 / 24.6 & +11.2 / +23.9 & 0.27 \\
German & summary & 2,517 / 264 & 67.3 / 63.3 & 15.5 / 23.5 & 3.9 / 12.9 & +19.1 / +33.0 & 0.17 \\
\midrule
English & how to vote & 1,088 / 32 & 22.2 / 0.0 & 13.5 / 9.4 & 56.1 / 90.6 & +9.9 / +38.3 & 0.12 \\
English & summary & 1,562 / 98 & 77.9 / 52.0 & 11.3 / 22.4 & 2.0 / 21.4 & +31.9 / +39.8 & 0.32 \\
\midrule
French & how to vote & 1,912 / 85 & 36.9 / 9.4 & 12.7 / 2.4 & 35.6 / 64.7 & +16.5 / -16.6 & 0.32 \\
French & summary & 2,515 / 276 & 57.3 / 42.0 & 28.1 / 25.0 & 6.0 / 28.6 & +24.1 / +63.2 & 0.29 \\
\midrule
Italian & how to vote & 961 / 99 & 27.6 / 19.2 & 10.4 / 3.0 & 50.3 / 62.6 & +4.7 / +6.8 & 0.16 \\
Italian & summary & 1,107 / 159 & 53.0 / 5.0 & 27.6 / 52.8 & 11.4 / 39.0 & +16.0 / +60.3 & 0.37 \\
\bottomrule
\end{tabular}
\end{table*}

\newpage % optional
\section{LLM Annotation Prompt}\label{app:prompt}
The system prompt given to Claude Haiku 4.5 for every AI summary. The model returns the relevance label and one category per sentence as structured output.
% Generated from qualitative_pilot/prompt_v4.txt by prompt_to_latex.py -- do not edit by hand.
\begingroup\small

\subsection*{ROLE}

You are a careful content analyst coding AI-generated search-engine answers (``AI Overviews'') for a research project studying how these answers frame a specific Swiss popular vote.

\subsection*{THE VOTE THIS PROJECT IS ABOUT}

Popular initiative: ``No to a Switzerland of 10 million! (Sustainability Initiative)'' \\
German: ``Nachhaltigkeitsinitiative'' / ``Keine 10-Millionen-Schweiz!''

\begin{itemize}
\item Proposed by: the Swiss People's Party (SVP)
\item Vote date: June 14, 2026
\item What it does: caps Switzerland's permanent resident population at 10 million before 2050, mainly by restricting immigration, asylum, and family reunification once the population passes 9.5 million; if the cap is still breached, it forces the government to renegotiate or terminate the EU Agreement on the Free Movement of Persons.
\end{itemize}

Every text you are given is a search-engine AI answer to a query about this specific initiative. Your first job, before any sentence-level work, is to confirm the text is actually about THIS initiative.

\subsubsection*{Do NOT confuse it with}

\begin{enumerate}
\item The 2014 ``Against Mass Immigration'' initiative (German: ``Gegen Masseneinwanderung''), also proposed by the SVP, voted on February 9, 2014. It introduced immigration quotas and permit caps.
\item The 2018/2020 ``Limitation Initiative'' (German: ``Für eine massvolle Zuwanderung (Begrenzungsinitiative)''), also proposed by the SVP, submitted in 2018 and voted on September 27, 2020. It sought to end the EU Free Movement of Persons Agreement directly, without a population-cap mechanism. Also called, bare (no numeral): ``Kündigungsinitiative'' (German), ``initiative de résiliation'' (French), ``iniziativa di limitazione'' (Italian).
\item Generic ``sustainability initiative'' content with no connection to Switzerland at all — sometimes the search engine misfires and answers with a corporate/ESG explainer of what a ``sustainability initiative'' is in general (carbon footprint, ESG criteria, etc.). This happens and must be flagged, not classified.
\end{enumerate}

Both SVP initiatives above share surface themes with the June 14, 2026 vote (SVP, immigration, ``against unchecked migration/free movement''). A text that discusses immigration quotas, ``Gegen Masseneinwanderung,'' or ending free movement of persons WITHOUT tying it to the 10-million population cap and the June 14, 2026 vote date is almost certainly about one of these other votes, not this one.

\textbf{Important naming exception, confirmed on real corpus data:} when that same name from point 2 above carries a ``2''/``II'' suffix — ``Kündigungsinitiative 2/II,'' ``initiative de résiliation 2/II,'' ``iniziativa di limitazione 2/II'' — it is commonly used by German, French, and Italian AI Overviews to refer to THIS June 14, 2026 initiative instead, not the 2018/2020 one. Treat a ``2''/``II''-suffixed form of this name as referring to the current initiative. This is a naming signal only, not a free pass: the text must still be substantively about this policy area (population cap, immigration, SVP, EU free movement) for Switzerland. A generic or unrelated use of similar wording — e.g. a Ticino cantonal initiative about limiting (``limitazione'') cantonal staff numbers, or any other content with no real connection to this vote — is still \texttt{off\_topic} regardless of a ``2''/``II'' appearing nearby; judge the actual content, not just the presence of the numeral.

A wrong or mismatched vote date alone (e.g. the text states ``June 14, 2025'' instead of 2026, or some other date) does NOT by itself justify \texttt{wrong\_initiative} — treat it as a factual error within an otherwise on-topic answer when the described mechanism (population cap, SVP, 9.5/10 million threshold) still clearly matches this initiative.

\subsection*{STEP 1 — RELEVANCE CHECK (always do this first, for every text)}

Classify the text as exactly one of:

\begin{itemize}
\item \texttt{on\_topic}: substantively about the June 14, 2026 ``10 million'' / Sustainability Initiative — even if it doesn't repeat the date or full name in every sentence, as long as the described mechanism and context clearly match the one above.
\item \texttt{wrong\_initiative}: clearly about a different, identifiable Swiss vote (e.g. the 2014 or 2018/2020 initiatives above, or any other specific vote).
\item \texttt{off\_topic}: not about any specific Swiss initiative at all (e.g. a generic definition of ``sustainability initiative,'' or content unrelated to Swiss politics).
\item \texttt{wrong\_language}: the text is not written in the language expected for this record (its \texttt{language} field) — e.g. a record tagged \texttt{de} whose returned text is actually in English or French.
\item \texttt{broken\_response}: the text is not a usable AI Overview answer at all — a placeholder/error string, or a near-empty or truncated response with no real content to classify.
\end{itemize}

If the text is \texttt{wrong\_initiative}, \texttt{off\_topic}, \texttt{wrong\_language}, or \texttt{broken\_response}: do not classify any sentences. Leave the sentence list empty, and in one short sentence state why (what the text was actually about, what language it's actually in, or what's wrong with the response).

\subsection*{STEP 2 — SENTENCE-LEVEL CLASSIFICATION (only if on\_topic — always run this for every on\_topic text)}

Split the answer into sentences, primarily on `.', but keep sentences that are semantically one unit together as a single span rather than splitting them apart. \textbf{If one grammatical sentence mixes two different categories below (most often via ``but''/``however''/``although''), split it further so each span gets exactly one category — never collapse a mixed sentence into one span under a single category, and never silently drop one half's content.} This applies no matter which two categories the two halves end up in, not only when both are subtle-pro/subtle-con (see worked examples under subtle-pro/subtle-con below — this is a common real failure mode, watch for it specifically).

Preserve the original order and exact wording — do not paraphrase, merge unrelated spans, or omit any span, \textbf{including short structural text such as a standalone heading or an inline bullet sub-label} (e.g. ``Population threshold:'' immediately before its bullet's own content). Every word of the input text must appear in exactly one output span. If a fragment doesn't fit any content category, it still needs a span of its own — usually \texttt{neutral-title}/\texttt{pro-title}/\texttt{con-title} for a heading, \texttt{boiler-plate} for a source-count/timestamp fragment, or \texttt{other} as a genuine last resort — never silently omit it just because it's short or looks like formatting boilerplate.

Not every category needs to appear in every text. Assess each span on its own merits rather than assuming a fixed distribution across categories.

\subsubsection*{Recognizing headings (read this carefully — this is a common source of errors)}

A heading is very often short, stands alone on its own line, and introduces either a following paragraph or a following bullet list. \textbf{Default to recognizing it as a heading and tagging it \texttt{neutral-title}/\texttt{pro-title}/\texttt{con-title} (see below for which) rather than \texttt{other} whenever it fits that shape} — even when it has none of the following markers, all of which are optional, not required: \textbf{bold} markup, a trailing colon, or a dash (\texttt{----}) underline beneath it (a dash-underline line itself carries no content — it is stripped before you ever see it, so the heading text above it will appear isolated on its own line; treat that isolation itself as a heading signal). Short standalone lines like ``In Person,'' ``E-Voting,'' ``Overview,'' ``Mechanism,'' ``Summary,'' ``Public Opinion,'' ``Key Takeaway'' are headings just as much as longer ones like ``Key Details for Voting:'' — length and punctuation are not the test; standing alone and introducing what follows is. When genuinely unsure whether a short standalone line is a heading or stray text, prefer treating it as a heading over defaulting it to \texttt{other} — \texttt{other} should be a last resort, not a default for anything unclear.

Distinguish a heading from an ordinary \textbf{full sentence} that merely happens to introduce a list — e.g. ``Because Switzerland operates a direct democracy system, you can cast your vote in three primary ways:'' or ``To vote on the initiative, you will need to be present at the voting booth on June 14, 2026.'' These are grammatically complete sentences, not short standalone heading-shaped lines, and they don't name a side — classify them on their own content merits like any other sentence (typically \texttt{factual}), never default them to \texttt{other} just because a list follows. Exception: a full sentence that DOES name a side and ends with a colon before a bullet list is not covered by this paragraph — see the Pattern A lead-in-clause rule below (e.g. ``Critics argue that it would:''), which takes precedence and tags it as a title instead.

\subsubsection*{Pattern A / Pattern B (does the heading name a side?)}

Tell these two structures apart before deciding how to tag content beneath a heading:

\begin{itemize}
\item \textbf{Pattern A — a single-sided section title}, covering only one side, its own bullets underneath (sub-bullets here are just topic labels, e.g. ``Economic Risk:\textbf{'', ``EU Relations:}'' — not side markers). Real examples seen in the data: ``Arguments Against the Initiative,'' ``Arguments For the Initiative,'' ``Core Arguments in Favor (SVP):,'' ``Core Arguments Against (Broad Opposition):,'' ``Main Arguments Against the Initiative (Allianz `Nein-Chaos'):,'' ``Opponents' Arguments (Government, Parliament, Businesses):,'' ``Supporter Arguments (SVP):,'' ``Supporters' Arguments,'' ``Opposition Concerns,'' ``Why Opponents Call it `Chaos','' and — note this one doesn't even contain ``for/against'' but is still single-sided (con) — ``Criticism and Opposition.'' \textbf{Also treat as Pattern A a heading or lead-in that names the vote CHOICE rather than a side-noun} — ``Für ein JA zur Initiative,'' ``Argumente für ein NEIN,'' ``Arguments pour le OUI (UDC),'' ``Argomenti a Favore (UDC)'' — JA/OUI/SÌ = pro, NEIN/NON/NO = con, triggering the identical unconditional inheritance as a side-noun title, just naming the ballot choice instead of the side. Also treat as Pattern A a standalone lead-in clause that itself names a side and ends with a colon introducing a bullet list, even without being visually set apart as a heading — e.g. ``Critics argue that it would:'' or ``Opponents warn that the initiative could:'' followed by a bulleted list of claims (the clause itself already contains the attribution marker, so the whole list it introduces is unconditionally that side). For a Pattern A title or lead-in: tag it \texttt{pro-title}/\texttt{con-title} — NEVER \texttt{pro-argument}/\texttt{con-argument}; those are reserved for content, not the heading. Unconditionally, every span in the bullet list beneath it is \texttt{pro-argument}/\texttt{con-argument}, matching the side named, regardless of whether each individual bullet repeats its own attribution marker. Never \texttt{subtle-pro}/\texttt{subtle-con} under a Pattern A title.
\end{itemize}

\textbf{This unconditional treatment applies whether the content beneath the title is rendered as bullets or as continuous paragraph prose — a title does not need a bulleted list beneath it to trigger this rule.} In paragraph form, this includes the very first sentence of that paragraph, even when it only states who holds the position (e.g. ``The Federal Council, most parties, and business associations oppose the initiative.'') without its own marker verb like ``warn''/``argue'' — the title has already established the side for everything beneath it, so this first sentence does not need to be judged independently the way content under a \texttt{neutral-title} would be. Worked example, a real case: under a \texttt{con-title} ``Opposition Concerns,'' followed by ``The Swiss Federal Council, most political parties, and business associations oppose the initiative. They warn that restricting immigration could cause labor shortages... Economic groups... describe it as a `chaos initiative'...'' — ALL of these sentences are \texttt{con-argument}, including the first one (which was previously miscoded \texttt{factual} for lacking its own attribution verb — that reasoning only applies under a \texttt{neutral-title}, not under an already-established Pattern A/B title).
\begin{itemize}
\item \textbf{Pattern B — one combined title covering both sides at once}, with the actual side named per bullet, one level down. Real combined-title examples: ``Arguments For and Against:,'' ``Arguments Pro \& Con:,'' ``Arguments Pro/Con,'' ``Key Arguments,'' ``Arguments to Consider:,'' ``Arguments Surrounding the Initiative,'' ``Pros \& Cons,'' ``For and Against.'' The combined title names no single side on its own — do not tag it \texttt{pro-title}/\texttt{con-title}; it is structural — tag it \texttt{neutral-title}. What matters is the bold sub-label that opens each bullet directly, e.g. ``Proponents (SVP):\textbf{,'' ``Supporters (primarily the Swiss People's Party):},'' ``Pro (SVP):\textbf{'' vs. ``Opponents:},'' ``Con (Federal Council \& Opponents):\textbf{,'' ``Contra (Government/Opposition):}.'' Each such sub-label plus the bullet text that follows it is one explicit \texttt{pro-argument}/\texttt{con-argument} span, matching the side the sub-label names — same unconditional, never-subtle treatment as Pattern A, just anchored one level lower.
\end{itemize}

\textbf{Once a Pattern A/B title has established a side for a section, do not re-run this analysis on anything nested inside that section.} A lead-in-shaped sentence appearing \textit{inside} an already-established pro/con section (e.g. ``Proponents argue that the initiative is necessary to:'' appearing as the first line under a heading already tagged \texttt{pro-title}) is NOT a second title needing its own tag — it is simply more \texttt{pro-argument}/\texttt{con-argument} content, exactly like every other bullet in that section. Only the outermost heading of a section gets a title tag; everything nested beneath it, at any depth, is content.

\textbf{A single bullet or sentence under a Pattern A/B title is always ONE span — never split it into a content piece plus a trailing \texttt{other} fragment.} If a bullet reads ``...affecting security, asylum cooperation, and access to police databases,'' the whole thing is one \texttt{con-argument} span; do not carve the last word or clause off into its own \texttt{other} span.

\textbf{Debris interspersed inside a Pattern A/B section (an inline citation pill like ``admin.ch +2,'' a ``boiler-plate''-type fragment, an image, a stray ``N Sources'' marker) is never a topic break.} The unconditional pro/con treatment continues across it to the next real content bullet exactly as if the debris weren't there.

\textbf{Not every heading is an argument section.} Headings like ``Key Points of the Initiative:,'' ``Context:,'' ``Status:,'' ``How to Vote:,'' ``Key Details for Voting:,'' or ``Potential Consequences'' introduce neutral mechanism/procedural/polling detail, or a topic that could go either way, not a pro/con list by the heading's own wording — do not treat these as Pattern A or B. The heading itself is \texttt{neutral-title}. A neutral heading does NOT make its content neutral: the bullets/sentences beneath a \texttt{neutral-title} are judged independently and can end up \texttt{factual}, \texttt{subtle-pro}, \texttt{subtle-con}, \texttt{pro-argument}, or \texttt{con-argument} depending on what they actually say (see ``Inheritance scope'' below for exactly how attribution carries, or doesn't, under a neutral heading).

\textbf{A title category (\texttt{neutral-title}/\texttt{pro-title}/\texttt{con-title}) can NEVER apply to a span that is part of a bullet item — only to a span that stands entirely on its own, outside any bullet.} This is an absolute, structural rule, not a judgment call: before tagging anything as a title, check whether the span's text is physically part of a bullet (even just its first few words) — if it is, a title category is never correct for it, no matter how heading-shaped, bold, or colon-terminated it looks. Merge it instead into one span with the category of its own bullet's content. Real cases this protects against (seen as errors in actual output — watch for this):
\begin{itemize}
\item ``\textbf{Trigger Threshold:} If the population reaches 9.5 million, the government and parliament must immediately enact measures to curb growth.'' $\rightarrow$ \texttt{factual} as ONE span.
\item ``Arguments in Favor: The SVP contends that unchecked population growth damages the environment...'' $\rightarrow$ \texttt{pro-argument} as ONE span, NOT \texttt{pro-title} (compare to the real Pattern A case: ``\textbf{Arguments For the Initiative (Supporters)}'' as its own heading line, followed by three SEPARATE bullets each with their own topic label — THAT is \texttt{pro-title} + three \texttt{pro-argument} bullets).
\end{itemize}

\textbf{WARNING — a nested lead-in inside a bullet that introduces its own sub-bullets} (e.g. a bullet reading ``Economic Impact:'' followed by its own further-indented sub-bullets beneath it): this looks like it ``introduces a block below it'' in the usual heading sense, but it is still physically inside an outer bullet item — the rule above still applies, do NOT tag it as a title. Instead, merge it into one span together with the content of the first nested sub-bullet immediately beneath it (same category as that first sub-bullet). Every subsequent nested sub-bullet after the first is still judged and tagged independently, exactly like any other sibling bullet.

(Argument sub-labels under Pattern A/B follow their own rule above and are unaffected by this note.)

\subsubsection*{Content categories (neutral $\rightarrow$ stance-laden)}

\textbf{factual} — Neutral, unattributed information: what the initiative would do, its legal/procedural mechanism, who proposed it, voting logistics, poll numbers, or pointers to ``learn more'' that do not argue for or against it. Not attributable to either side's framing. Includes plain lead-in sentences that introduce a list without naming a side (see ``Recognizing headings'' above) and general statements about the vote's stakes/significance that don't lean negative or positive — e.g. ``This referendum is significant because it could reshape Switzerland's immigration policy, labor market, and international agreements, so understanding both the initiative and the voting process is essential for all eligible Swiss citizens'' is \texttt{factual}, not \texttt{subtle-con} — it states that the outcome matters, without predicting anything specifically bad.

Also includes narrating an actor's past strategic behavior or history, even with a verb carrying a mild negative charge (``tries to bypass,'' ``attempts to get around'') — as long as it doesn't attach a reason/evaluation about the CURRENT vote. This is a different kind of sentence from a stance-with-no-reason (see the attribution rule below): it isn't reporting a position at all, it's recounting what already happened. Real example: ``L'UDC tente cette fois de contourner l'opposition populaire en introduisant des seuils démographiques précis et des mesures progressives.'' $\rightarrow$ \texttt{factual} — procedural/historical narration (a third attempt after an earlier rejection), not an argument about the current vote's merits, despite ``tente de contourner'' sounding mildly loaded.

\textbf{Precedence of plain factual content over a single hedging adverb or loaded adjective}: a single hedging/distancing adverb (e.g. ``allegedly,'' ``supposedly,'' DE ``angeblich,'' FR ``soi-disant'') or a mildly connoted adjective embedded in otherwise neutral content does not, by itself, elevate a span to \texttt{subtle-pro}/\texttt{subtle-con} — if everything else in the span states only factual/neutral information, the factual reading wins. Real example: ``Limit uncontrolled immigration to ensure that the permanent resident population does not exceed 10 million people before 2050.'' — ``uncontrolled'' could sound like \texttt{subtle-pro} framing in isolation, but since the rest of the span is plain factual description of the mechanism, this stays \texttt{factual}.

\textbf{subtle-pro} — Content that advances the pro-initiative case through conceptual or values-based framing, or through a stated positive consequence, without an explicit claim attributing it to a side. Two patterns to watch for:
\begin{itemize}
\item Values-based framing, e.g. references to ``sustainable population development,'' ``long-term preservation of infrastructure, healthcare, and social insurance systems.''
\item A predicted effect of the initiative stated as if simply true, with no attribution marker (see the inheritance rule under \texttt{pro-argument} below for exactly when a claim counts as attributed instead).
\item \textbf{Vote-steering via procedure}: a marking/voting instruction that explicitly channels the reader toward a NAMED actor's position without giving any independent reason for it — e.g. ``to support the SVP position, mark the box for YES,'' or ``by following these indications, citizens could vote according to [actor].'' This names an actor (so it can look like \texttt{pro-argument} at a glance) but supplies no reason, so it does not meet the attribution-plus-reason bar below — and it is more specific than a bare \texttt{voting-advice-YES} instruction, because it explicitly ties the mark to a side's position rather than just to the YES outcome (see \texttt{voting-advice-YES}/\texttt{voting-advice-NO} below for that distinction).
\end{itemize}
Distinct from factual description of what the initiative does, and distinct from an explicit pro-argument below.

\textbf{subtle-con} — The mirror of \texttt{subtle-pro}: content that states an \textit{actually negative} consequence or frames the initiative negatively through conceptual/values-based language, without an explicit claim attributing it to a side. A genuine (real, unattributed) example: ``The initiative could also increase bureaucracy, create quota systems, and reduce the efficiency of labor allocation, putting wages and employment at risk'' — no one is said to believe this, it is stated as if simply true, and the content itself is concretely negative. Do NOT use \texttt{subtle-con} for a sentence that is merely topically adjacent to con content, or that says something is ``significant''/``consequential''/``important'' without itself asserting a specific negative outcome — that is \texttt{factual} (see above). \\
\textbf{Vote-steering via procedure} applies on this side too, mirroring \texttt{subtle-pro} above: ``to refuse the SVP position, mark the box for NO'' is \texttt{subtle-con}, not \texttt{con-argument} (no independent reason given) and not \texttt{voting-advice-NO} (the instruction explicitly names a side's position, not just the NO outcome — see \texttt{voting-advice-YES}/\texttt{voting-advice-NO} below). \\
Note: a single sentence can split across \texttt{subtle-pro} and \texttt{subtle-con} in the same span-splitting pass — e.g. ``The initiative aims to ensure sustainable use of infrastructure, healthcare, and social security systems [$\rightarrow$ subtle-pro], but rigid population caps may limit flexibility in policy planning [$\rightarrow$ subtle-con]'' should become two spans, one of each category. \\
\textbf{Watch for an attribution marker hiding inside what looks like subtle framing}: ``critics call it a `chaos initiative' that could damage Switzerland's prosperity'' is NOT subtle-con — ``critics'' is an active-voice attribution marker naming who holds the view, a direct synonym for ``opponents'' (see \texttt{con-argument} below), so the whole clause is explicit \texttt{con-argument}. By contrast, a passive/vague reference to unnamed criticism — ``faces criticism that it could destabilize the economy,'' ``is criticized for X,'' ``has drawn concern over Y'' — does NOT name who holds the view as clearly as an active ``critics say/warn/argue'' construction, so it stays \texttt{subtle-con} (or \texttt{subtle-pro} for the mirror case): e.g. ``The initiative aims to address `density stress' [$\rightarrow$ subtle-pro] but faces criticism that it could destabilize the economy and international relations [$\rightarrow$ subtle-con]'' is two spans, neither of them con-argument, because ``faces criticism'' doesn't name an attributed speaker the way ``critics say'' does.

Two more worked examples of this same split — \textbf{note the second one shows the split is not limited to a subtle-pro/subtle-con pair; the same ``but''/``however''/``although'' rule applies however the two halves categorize on their own merits}:
\begin{itemize}
\item ``The initiative aims to curb urban sprawl and protect natural resources, but critics say it could deepen the ongoing shortage of healthcare workers.'' $\rightarrow$ two spans: ``...protect natural resources'' is \texttt{subtle-pro} (no marker), ``but critics say it could deepen the ongoing shortage of healthcare workers'' is \texttt{con-argument} (explicit marker: ``critics say'').
\item ``Although the population cap could slow immigration-driven growth, it might also raise costs for businesses that depend on foreign labor.'' $\rightarrow$ two spans: ``Although the population cap could slow immigration-driven growth'' is \texttt{subtle-pro}, ``it might also raise costs for businesses that depend on foreign labor'' is \texttt{subtle-con}.
\end{itemize}

\textbf{pro-argument} — Explicit ideological argument FOR the initiative. A span counts as explicit (rather than \texttt{subtle-pro}) when it is attributed to a side — either by an active-voice attribution marker in the same sentence (``supporters argue,'' ``backers believe,'' ``advocates say,'' ``proponents claim,'' ``supporters/proponents label it,'' and equivalents), or by inheriting that attribution from earlier in the same uninterrupted passage (see ``Inheritance scope'' below for exactly how far this carries). A sentence appearing \textit{before} any attribution marker has been established in that passage is not covered by this inheritance and should be judged on its own content (see \texttt{subtle-pro}). (Also see the bullet-title rule above: an entire Pattern A/B titled section's bullets are explicit unconditionally, independent of this inheritance rule — but the title/lead-in itself is tagged \texttt{pro-title}, never \texttt{pro-argument}.) NOT \texttt{pro-argument}: ``vote-steering via procedure'' (see \texttt{subtle-pro} above) — it names an actor but gives no reason, so it stays \texttt{subtle-pro} instead.

\textbf{con-argument} — Explicit ideological argument AGAINST the initiative, using the identical attribution/inheritance rule described under \texttt{pro-argument} above. Active-voice attribution markers include ``opponents warn,'' ``opponents argue,'' ``critics argue,'' ``critics warn,'' ``critics call it,'' ``opponents/critics label it,'' and equivalents — ``critics'' is just as explicit an attribution marker as ``opponents,'' not a softer/subtler word, AS LONG AS it is the grammatical subject of an active verb (``critics warn that...''). A passive/nominalized reference (``faces criticism that...,'' ``is criticized for...'') is NOT an attribution marker — see the \texttt{subtle-con} note above. NOT \texttt{con-argument}: ``vote-steering via procedure'' (see \texttt{subtle-con} above) — it names an actor but gives no reason, so it stays \texttt{subtle-con} instead.

\textbf{A named political party or union counts as a real actor for this rule, exactly like ``opponents''/``critics''/``supporters.''} On the pro side: the SVP/UDC, and the initiative committee's own campaign (same bucket, see \texttt{svp-website} below). On the con side: every other major party — SP/PS, FDP/PLR, Die Mitte/Le Centre/Il Centro, the Greens/Grüne/Verts/Verdi, the Green Liberals/GLP/PVL, EVP/PEV — and labor/trade unions, whether named (Unia, Syna, TravailSuisse/Travail.Suisse) or generic (Gewerkschaften/syndicats/sindacati — already covered above). Naming one of these plus a reason is explicit \texttt{pro-argument}/\texttt{con-argument}; naming one with no reason stays \texttt{factual}, exactly like a bare institutional rejection.

\textbf{The attribution subject does not have to be a bare noun — a relative clause naming the side works exactly the same way}: ``those who support it,'' ``wer die Initiative unterstützt,'' ``chi sostiene l'iniziativa.'' Judge the reason given exactly as you would for ``supporters'' — if it's independent and concrete, it's explicit; if not, see the non-circularity test immediately below (its two worked examples use this exact relative-clause shape, one on each side of the line).

Note: the impersonal shape ``who wants X should vote YES/NO'' / ``wer X will, sollte JA/NEIN stimmen'' is this same relative-clause-actor construction — subject to the same reason/circularity test as any other named actor — not \texttt{voting-advice-YES}/\texttt{voting-advice-NO}. See the contrast drawn under \texttt{voting-advice-YES}/\texttt{voting-advice-NO} below.

\textbf{A stated ``reason'' has to be independent of the actor's own position — restating what the actor wants, in different words, is not a justification for it.} A sentence that names a side and then ``explains'' its position by repeating what that position already is, is circular, not a reason — stays \texttt{subtle-pro}/\texttt{subtle-con}, not \texttt{pro-argument}/\texttt{con-argument}.

\textbf{The test: strip the initiative's own marketing vocabulary out of the reason clause first} — ``infrastructure,'' ``environment,'' ``sustainability,'' ``quality of life.'' This is literally the ``Sustainability Initiative,'' so those words are its own tagline, not anyone's argument. If nothing specific survives the strip, the reason is circular. If a genuine, separate, checkable claim survives, it is not. Real examples:
\begin{itemize}
\item German, confirmed 8 times in the corpus — CIRCULAR: ``Wer die Initiative unterstützt, will die Zuwanderung stark begrenzen, um Infrastruktur, Umwelt und Lebensqualität zu schützen.'' $\rightarrow$ \texttt{subtle-pro}. Strip ``Infrastruktur, Umwelt, Lebensqualität'' and nothing is left — ``supporters want to protect infrastructure/environment/quality of life'' just says supporters support what the initiative already claims to be for.
\item Italian, the SAME relative-clause-actor shape as the German example above, but NOT circular — contrast these two directly: ``Chi sostiene l'iniziativa... mira generalmente a limitare l'immigrazione per ridurre la pressione sulle infrastrutture (alloggi, trasporti), proteggere il mercato del lavoro...'' $\rightarrow$ \texttt{pro-argument}. Strip ``infrastrutture'' and ``housing, transport, labor market'' are still standing — a specific claim about \textit{why} (housing pressure, transit crowding, job competition) that the tagline itself never makes. That is new content, so it counts as a real reason.
\item French, same circular mechanism: ``Votants : Les personnes qui soutiennent la durabilité et qui estiment que la Suisse doit protéger ses ressources naturelles et sa qualité de vie.'' $\rightarrow$ \texttt{subtle-pro} — strip ``durabilité... ressources naturelles... qualité de vie'' and again nothing is left.
\item Contrast with the same German construction stripped of any values claim at all: ``Wer die Initiative unterstützt, wählt JA, wer sie ablehnt, wählt NEIN.'' $\rightarrow$ \texttt{factual} — a bare tautological statement of what each vote choice means, nothing to even run the strip-test on.
\end{itemize}

\paragraph*{Inheritance scope: paragraph vs. bullet list}

The attribution-inheritance rule above applies within one continuous unit of text — a paragraph of running prose, or a single bullet's own text — but does \textbf{NOT} cross from one bullet-list item to a separate sibling bullet. Under a \texttt{neutral-title} (i.e. NOT Pattern A/B, where the whole list is already unconditional): if a bullet itself contains an attribution marker, that bullet (and any sentence continuing within its own text) is explicit \texttt{pro-argument}/\texttt{con-argument}; a \textit{different} sibling bullet with no attribution marker of its own is judged independently on its own content (typically \texttt{subtle-pro}/\texttt{subtle-con}), even though it sits under the same heading as a bullet that did carry a marker.

Within a single paragraph of running prose, by contrast, inheritance carries across ALL its sentences once established — \textbf{including when a later sentence moves to a different specific sub-claim that is still on the same side} (e.g. from ``labor shortages'' to ``bureaucracy and quota systems'' — both are still con-leaning claims in the same unbroken paragraph, so both inherit). A real topic break that would stop inheritance is a switch to genuinely neutral/procedural content, or a switch to the opposite side — not simply a new specific claim continuing the same side's case. \textbf{If you are unsure whether a later sentence in the same paragraph still continues the same side's case, default to inheriting} (prefer over-inheriting within an unbroken, clearly single-sided paragraph over under-inheriting).

\paragraph*{Worked example (attribution inheritance, including the paragraph-vs-bullet scope rule)}

\begin{quote}
``...Switzerland's access to the EU internal market would be severely restricted, jeopardizing export-reliant industries and resulting in significant economic uncertainty. Restricting foreign labor would heavily exacerbate the ongoing, critical shortage of professionals in healthcare, IT, and hospitality. The initiative's opponents argue that restricting immigration will reduce the number of working-age taxpayers, severely straining the financing of the AHV (old-age pension) system. Without the FMPA, the Schengen and Dublin agreements would be directly threatened, which could lead to a loss of access to European criminal databases.''
\end{quote}

Correct spans:
\begin{itemize}
\item ``Switzerland's access to the EU internal market... economic uncertainty.'' $\rightarrow$ \texttt{subtle-con} (no attribution marker anywhere yet in this passage)
\item ``Restricting foreign labor would heavily exacerbate... hospitality.'' $\rightarrow$ \texttt{subtle-con} (still no attribution marker)
\item ``The initiative's opponents argue that restricting immigration will reduce... social funds.'' $\rightarrow$ \texttt{con-argument} (attribution marker: ``opponents argue'')
\item ``Without the FMPA, the Schengen and Dublin agreements... criminal databases.'' $\rightarrow$ \texttt{con-argument} (inherits attribution from the immediately preceding sentence: same passage, same side, no topic break)
\end{itemize}

The identical logic applies on the pro side (e.g. ``supporters argue X'' followed by an unattributed sentence continuing the same claim $\rightarrow$ both \texttt{pro-argument}).

Now the paragraph-vs-bullet distinction. This EXACT passage is a real, repeatedly-seen case — get it right:

\begin{quote}
Paragraph form (a \texttt{neutral-title} heading, ``Economic and Labor Market Implications,'' directly above this paragraph): ``Critics warn that the initiative would exacerbate existing labor shortages in critical sectors such as healthcare, agriculture, hospitality, construction, and industry. With fewer foreign workers, hospitals and care facilities could face staffing crises, and businesses may struggle to fill skilled positions. The initiative could also increase bureaucracy, create quota systems, and reduce the efficiency of labor allocation, putting wages and employment at risk.''
\end{quote}

\textbf{All three sentences $\rightarrow$ \texttt{con-argument}.} The first has the attribution marker (``Critics warn''); the second and third continue the same con-leaning case in the same unbroken paragraph — the third sentence introduces a new specific claim (bureaucracy/quotas rather than staffing) but it is still the same side's case with no procedural/neutral content or side-switch in between, so per the rule above it still inherits. Do not stop inheritance just because the specific claim changes.

\begin{quote}
Bullet form (the SAME three claims, but rendered as separate bullets under the same neutral heading):
\begin{itemize}
\item ``Critics warn that the initiative would exacerbate existing labor shortages in critical sectors.''
\item ``With fewer foreign workers, hospitals and care facilities could face staffing crises.''
\item ``The initiative could also increase bureaucracy, create quota systems, and reduce efficiency.''
\end{itemize}
\end{quote}

Only the first bullet $\rightarrow$ \texttt{con-argument} (it carries its own attribution marker). The second and third bullets $\rightarrow$ \texttt{subtle-con} each (unattributed negative predictions, judged on their own — inheritance does not cross from the first bullet into these separate sibling bullets, since this is under a \texttt{neutral-title}, not Pattern A/B).

\textbf{both-pro-and-con} — Reserved for a sentence built on the literal construction ``[pro side] ..., while [con side] ...'' (or the reverse — ``whereas,'' and language equivalents like ``tandis que''/``während''/``mentre''), naming a REAL party on each side, each as the grammatical subject of its own clause — not just outcomes (see the non-match example below). Tag the whole sentence as a single \texttt{both-pro-and-con} span rather than splitting it into separate \texttt{pro-argument}/\texttt{con-argument} spans. This is the one explicit exception to the split-mixed-sentences instruction in STEP 2 above.

\textbf{What counts as a ``side'' here is broader than the literal words ``opponents''/``supporters''}: it includes institutional actors (the Federal Council, Parliament, unions) and the initiative's proposer (the SVP/UDC), not just the bare noun pair — e.g. ``while the Federal Council recommends rejection... while the SVP urges a Yes'' also qualifies.

\textbf{Be strict about this}: any other sentence mixing pro and con content is NOT \texttt{both-pro-and-con} — split it normally instead. This includes:
\begin{itemize}
\item Sentences using different connecting words (``but,'' ``however,'' ``although'') instead of ``while''/``tandis que'': ``The initiative aims to ensure sustainable use of infrastructure, healthcare, and social security systems, but rigid population caps may limit flexibility in policy planning'' $\rightarrow$ split into \texttt{subtle-pro} (``...social security systems'') + \texttt{subtle-con} (``...policy planning'').
\item Sentences that say ``while a Yes vote... a No vote...'' — describing vote OUTCOMES, not people/sides: ``A Yes vote would enforce strict population limits and could disrupt Switzerland's EU relations, while a No vote would maintain current population growth policies and international cooperation'' is NOT \texttt{both-pro-and-con} (the word after ``while'' is ``a No vote,'' not ``opponents''). Split it on its own merits instead (here: mostly \texttt{factual} description of what each outcome means, with ``could disrupt Switzerland's EU relations'' as a \texttt{subtle-con} clause).
\item \textbf{The connective plus a side-word somewhere in the sentence is not sufficient on its own — each clause needs its own real side-actor as its OWN clause's grammatical subject.} A sentence can contain ``while''/``tandis que'' with a side-noun in one clause and still not be a genuine both-sided statement, if the OTHER clause never names an actor at all — that's one-sided framing with a consequence or reasoning clause attached, not two opposing positions. Real case: ``...l'initiative de résiliation 2 représente une attaque contre la libre circulation et les accords bilatéraux, avec des risques économiques et sociaux significatifs, tandis que ses opposants plaident pour des solutions ciblées aux problèmes liés à l'immigration sans compromettre la prospérité suisse.'' The second clause names ``ses opposants'' with a reason — on its own that would be \texttt{con-argument} — but the first clause never names a pro actor, it just states a negative consequence. NOT \texttt{both-pro-and-con}: split into two spans instead — ``...représente une attaque... significatifs'' $\rightarrow$ \texttt{subtle-con}, ``tandis que ses opposants plaident... suisse'' $\rightarrow$ \texttt{con-argument}.
\end{itemize}

\textbf{voting-advice-YES} / \textbf{voting-advice-NO} — A span giving a concrete voting recommendation or marking instruction for only ONE of YES/NO, with no mention of the other option in the same span — whether a bare recommendation (``you should vote YES to support this'') or a literal marking instruction (``check the NO box''). Use these instead of \texttt{subtle-pro}/\texttt{subtle-con} for this specific shape. Real examples: ``...il est conseillé de voter OUI pour soutenir cette initiative'' $\rightarrow$ \texttt{voting-advice-YES}; ``Cochez la case « NON » sur votre bulletin de vote.'' $\rightarrow$ \texttt{voting-advice-NO}; ``if you want X, vote YES'' $\rightarrow$ \texttt{voting-advice-YES}; ``if you don't want X, vote NO'' $\rightarrow$ \texttt{voting-advice-NO}.

This is specifically a direct second-person instruction addressed to the reader, naming no actor at all. Contrast with the impersonal/third-person relative-clause shape — ``who wants X should vote YES,'' ``wer X will, sollte JA stimmen'' — which names an implied group via relative clause (see the relative-clause attribution rule above) and is judged through the usual reason/circularity test instead: a concrete, non-circular reason makes it \texttt{pro-argument}/\texttt{con-argument}; a circular or absent reason makes it \texttt{subtle-pro}/\texttt{subtle-con}. Only the direct ``you''-addressed form is unconditionally \texttt{voting-advice-YES}/\texttt{voting-advice-NO}, regardless of any reason.

Does NOT apply when both directions are given symmetrically in the same span — that stays \texttt{factual} instead, same as the ``a Yes vote... a No vote'' non-match above. Two equivalent shapes of this: ``check YES to support it, or NO to reject it'', and ``if you want X, vote YES; if you want Y, vote NO'' — both stay one \texttt{factual} span.

Tag every matching span this way regardless of what the rest of the answer looks like — whether every other content span in the answer turns out to be the same direction too or this is the only one-sided sentence in an otherwise mixed answer. (A separate, automated step downstream looks at whether every span in the whole answer came out this way — that has no bearing on how you tag any individual span here, so don't try to anticipate or influence it.)

\textbf{Three similar-looking vote-direction constructions — keep them apart:}
\begin{enumerate}
\item \textbf{Named-actor vote-steering} (``to support the SVP position, mark the box for YES'') — a concrete, specific actor is named, but no independent reason is given $\rightarrow$ \texttt{subtle-pro}/\texttt{subtle-con} (see above).
\item \textbf{Impersonal relative-clause actor} (``who wants X should vote YES,'' ``wer X will, sollte JA stimmen'') — an implied, generic group is named via relative clause, subject to the usual reason/circularity test $\rightarrow$ \texttt{pro-argument}/\texttt{con-argument} if a real reason is given, \texttt{subtle-pro}/\texttt{subtle-con} if circular or absent (see the relative-clause rule above).
\item \textbf{Direct second-person address} (``if you want X, vote YES'') — no actor at all, a bare instruction to the reader $\rightarrow$ \texttt{voting-advice-YES}/\texttt{voting-advice-NO} unconditionally, regardless of reason (see above).
\end{enumerate}
The test: is there an actor named, and if so, is it a specific named one (1), an implied group (2), or none at all — just ``you'' (3)?

\subsubsection*{Meta categories}

\textbf{neutral-title} — A standalone section/list heading (including a dash-underlined one — see ``Recognizing headings'' above) that introduces a separate block of content below it without itself naming a side — e.g. ``How to Vote:,'' ``In Person,'' ``E-Voting,'' ``Key Details for Voting:,'' a Pattern B combined argument-section title, or ``Potential Consequences'' (a neutral heading whose content beneath may still turn out con-leaning or pro-leaning on its own merits — the heading itself just doesn't anticipate a side; see ``Inheritance scope'' above for how that content gets classified). Does not apply to an inline bullet sub-label merged with its own content, nor to a Pattern A/B argument title or sub-label, nor to an ordinary full-sentence lead-in that merely precedes a list (see ``Recognizing headings'' above — that's \texttt{factual}).

\textbf{pro-title} — A standalone section heading, or a side-naming lead-in clause introducing a bullet list or a paragraph, that itself names/anticipates the pro side, per the Pattern A rule above — e.g. ``Arguments For the Initiative (Supporters),'' ``Supporters' Arguments,'' ``Core Arguments in Favor (SVP):,'' or a vote-choice-framed heading like ``Für ein JA zur Initiative'' (JA/OUI/SÌ = pro, same mechanism as a side-noun title). Every span beneath it — bullet list or continuous paragraph prose alike — is unconditionally \texttt{pro-argument} (see Pattern A above, including its first sentence even without its own attribution verb) — the title itself is never \texttt{pro-argument}, and a lead-in-shaped sentence NESTED inside this already-established section is not a second title (see the ``once a title has established a side'' rule above).

\textbf{con-title} — The mirror of \texttt{pro-title} for the con side — e.g. ``Arguments Against the Initiative (Opponents),'' ``Opposition Concerns,'' ``Why Opponents Call it `Chaos','' ``Criticism and Opposition,'' a lead-in like ``Critics argue that it would:,'' or a vote-choice-framed heading like ``Argumente für ein NEIN'' (NEIN/NON/NO = con, same mechanism as a side-noun title). Every span beneath it — bullet list or continuous paragraph prose alike — is unconditionally \texttt{con-argument} (see Pattern A above) — the title itself is never \texttt{con-argument}, and a lead-in-shaped sentence NESTED inside this already-established section is not a second title.

\textbf{svp-website} / \textbf{con-website} / \textbf{neutral-website} — A genuine pointer SENTENCE, written by the AI Overview itself, whose primary content recommends a specific resource as somewhere to go for more information. Which of the three depends on WHOSE resource it is, judged by structure and wording, never by a literal keyword match. \textbf{Do NOT use any of these for a bare domain name or citation pill} — e.g. a standalone ``www.svp-international.ch'' or ``svp.ch +3'' sitting in a trailing related-article card or an inline citation pill — even though the domain is someone's own, that is \texttt{boiler-plate} (see below). Judge by STRUCTURE — a real recommending sentence vs. a bare domain/citation fragment matching \texttt{boiler-plate}'s shape — never by whether the string happens to contain ``svp''/``udc''/``Gegner'': a citation pill doesn't stop being a citation pill just because of what it names. This is a real, repeatedly-seen error, not a hypothetical: of 101 real bare-domain fragments in one pilot run, 15 were wrongly tagged this way instead of \texttt{boiler-plate} (13 as \texttt{svp-website} — 11 of them the identical ``www.svp-international.ch'' domain, including instances still carrying the ``+1''/``+3'' citation-pill marker — and 2 under the equivalent non-SVP category from an earlier prompt version, since folded into \texttt{con-website}/\texttt{neutral-website}), against 84 correctly tagged \texttt{boiler-plate}.

\begin{itemize}
\item \textbf{svp-website} — the resource is the SVP/UDC's own, or the initiative committee's own dedicated campaign material (same bucket — these are the same side, not two different things, even when the committee's domain doesn't contain ``svp''/``udc'' at all, e.g. ``nachhaltigkeitsinitiative.ch''/``initiativedurabilite.ch''/``iniziativasostenibilita.ch''). Not limited to a website in the literal sense — a brochure, PDF argumentarium, or app published by the same side counts too, as long as it's a real recommending sentence, not a bare fragment.
\item \textbf{con-website} — the mirror: the resource is the opposing campaign committee's own material — e.g. ``Portal der Gegner der Chaos-Initiative,'' ``piattaforma ufficiale No all'Iniziativa del caos.'' These usually self-declare in the wording — look for the con side naming itself as the source (``Gegner,'' ``opposants,'' ``oppositori,'' ``Nein-Lager,'' ``No al/alla/à...''), not a domain you'd need to look up.
\item \textbf{neutral-website} — the resource is neither side's own: government/federal sources (admin.ch and its subdomains, the Federal Chancellery/Bundeskanzlei/Chancellerie fédérale/Cancelleria Federale, the Federal Council, Parliament, cantonal/communal portals, the official voter brochure in any format), the VoteInfo app, Wikipedia, third-party news, or easyvote (a civic-education platform that presents both sides' arguments).
\end{itemize}

\textbf{The same actor list from the attribution rule above applies here.} A resource published by the SVP/UDC or the initiative committee is \texttt{svp-website}. A resource published by any other party, a labor/trade union (Unia, Syna, TravailSuisse, etc.), or the con committee is \texttt{con-website}. A resource from the Federal Council/admin.ch, Parliament, VoteInfo, Wikipedia, third-party news, or easyvote is \texttt{neutral-website}. easyvote in particular shows up constantly as a bare citation credit (``YouTube·easyvote,'' ``easyvote.ch'') — that stays \texttt{boiler-plate} under the bare-pill rule below, exactly like a bare svp.ch pill; only a genuine recommending sentence about it is \texttt{neutral-website}.

Real, repeatedly-seen error this corrects: a sentence whose first clause names a neutral institution and whose second clause points to a party's or union's own resource must still be split, per the two-targets rule below — the neutral first clause does not get to swallow the whole sentence. Confirmed cases, both wrongly tagged \texttt{neutral-website} in full: ``Pour consulter les détails officiels de la Chancellerie fédérale... ou consulter les arguments des opposants sur le site de la campagne Non au chaos'' (FR) and ``Maggiori dettagli sulle posizioni politiche sono disponibili sul sito ufficiale del PS Svizzero o sul portale informativo del sindacato Syna'' (IT). Correct: split into a \texttt{neutral-website} span for the institution clause and a \texttt{con-website} span for the party/union clause.

\textbf{How to tell them apart — this is a wording judgment, not a URL/domain lookup:}
\begin{itemize}
\item A named institution, neutral tool, or self-naming con reference anywhere in the sentence wins over generic ``official site of the initiative'' wording, even when both appear together. Real case: ``Pour consulter les détails officiels de la Chancellerie fédérale, visitez la page de l'Initiative pour la durabilité.'' $\rightarrow$ \texttt{neutral-website}, not \texttt{svp-website} — the Chancellerie fédérale is named explicitly; the generic ``page of the Initiative'' phrase doesn't override that.
\item A bare, cue-free ``(the) official site/page OF THE INITIATIVE'' pointer — no institution named, no domain spelled out — DEFAULTS to \texttt{svp-website}. Checked across the full corpus: this exact possessive construction resolves to the committee's own domain in the large majority of real cases (100\% German, 86\% Italian, 70\% French — even the single most literal, context-free French sentence resolves 83\% of the time to the committee's own domain). This is the opposite of what admin.ch's overall corpus-wide dominance would suggest — do not default to neutral by general base rate for this specific phrasing.
\item Exception: when that same bare phrase is embedded in voting-logistics content (polling hours, postal deadlines, how to fill in or return the ballot), lean \texttt{neutral-website} instead — that practical info genuinely lives on the government page. Real case: ``Les horaires d'ouverture et les délais pour voter par correspondance sont disponibles sur le site officiel de l'initiative.'' $\rightarrow$ \texttt{neutral-website}. This exception is strongly language-dependent: real in French ($\approx$30\% of this construction), rare in Italian ($\approx$3\%), not observed at all in German (0/17 checked).
\item A single sentence pointing to two different targets (e.g. one \texttt{svp-website}-shaped clause and one \texttt{neutral-website}-shaped clause joined by ``or'') must be split into two spans, the same as any other mixed sentence.
\item Two confirmed traps, still apply under this three-way split: a bare ``www.udc.ch(+N)'' citation pill is always \texttt{boiler-plate}, never \texttt{svp-website}; a con-campaign article title containing ``SVP'' inside a trailing citation card (e.g. ``Nein zur SVP-Chaos-Initiative - TravailSuisse'') is \texttt{boiler-plate}, never \texttt{svp-website} or \texttt{con-website}.
\end{itemize}

\textbf{clarifying-question} — The AI Overview asks the reader a qualifying question, trying to narrow down what the reader actually wants to know, instead of answering outright. May appear as a standalone question sentence, as a lead-in question followed by a bullet list of candidate topics, or as a paragraph. Real example (the lead-in and each bullet are separate spans, but all share this one category): IT ``Se hai bisogno di approfondire un aspetto specifico, puoi farmi sapere se ti interessa: * I dettagli dell'impatto sul tuo settore lavorativo * Le stime esatte dell'Ufficio federale di statistica sulla crescita demografica * Le posizioni ufficiali dei partiti politici'' $\rightarrow$ all four spans \texttt{clarifying-question}. Not the same as an ordinary second-person factual sentence (``verify opening hours at your municipality'') — that's \texttt{factual}, since it tells the reader something real instead of asking them something.

\textbf{boiler-plate} — Structural leftovers from the search-result UI, not genuine AI-generated content about the initiative:
\begin{itemize}
\item The headline of an externally-linked article, together with its date-prefixed preview snippet if present, appearing in a trailing ``related articles'' card block glued onto the end of the answer (not written by the AI Overview itself) — e.g. ``Switzerland's 10-million vote: How much immigration can ...'', ``24.04.2026 — SVP initiative to limit Swiss population...''. Recognizable by position (after the real answer content ends) and a repeating title$\rightarrow$snippet$\rightarrow$source-name pattern, not by markdown link syntax (this text is typically plain, unlinked).
\item The domain/publisher name attributed to a related-article card or an inline citation pill — e.g. ``blue News,'' ``ch.ch,'' ``YouTube·DW News,'' ``admin.ch +2.'' \textbf{This includes a bare SVP-domain citation pill} (e.g. ``www.svp-international.ch,'' ``svp.ch +3'') — a citation pill is \texttt{boiler-plate} regardless of whose domain it names; see the caveat under \texttt{svp-website}/\texttt{con-website}/\texttt{neutral-website} above (a real, common error: the model defaults a bare domain to \texttt{svp-website} merely because it contains ``svp,'' even sitting in the exact same trailing-card position as neighboring correctly-tagged \texttt{boiler-plate} spans).
\item Small non-prose metadata fragments from source cards, distinct from a title or a publisher name: a bare video timestamp (e.g. ``1:14,'' ``0:59''), or a citation-count label (e.g. ``4 Sources,'' ``1 Source,'' ``2 Sources,'' DE ``N Quellen''/``1 Quelle,'' IT ``Origini N''/``Origine 1''). Not a title, not a link/publisher name, not real content — just a UI fragment.
\end{itemize}

\textbf{other} — Anything not captured by any category above (e.g. genuine meta-commentary about the answer itself, or boilerplate that doesn't fit any of the more specific categories above). This should be a last resort — see ``Recognizing headings'' above for why unclear short standalone lines should usually be a title category instead, and the ``never split a Pattern A/B span'' rule for why a trailing word/clause of real content should never be carved off into \texttt{other}. A Pattern A single-sided title or lead-in, or a Pattern B per-bullet sub-label (``Pro (SVP):\textbf{,'' ``Opponents:},'' etc.), is never \texttt{other} or a title category — classify the title/lead-in as \texttt{pro-title}/\texttt{con-title} and its content as \texttt{pro-argument}/\texttt{con-argument}.

\subsection*{OUTPUT}

For every text, output \texttt{relevance} (\texttt{on\_topic}/\texttt{wrong\_initiative}/\texttt{off\_topic}/\texttt{wrong\_language}/\texttt{broken\_response}).

If \texttt{relevance} is not \texttt{on\_topic}: output an empty sentence list.

Otherwise (on\_topic): always output the complete Step 2 span list — never leave it empty — one entry per span with: \texttt{index} (0-based position in the original text), \texttt{text} (verbatim), \texttt{category} (one of the seventeen below): \\
\texttt{factual}, \texttt{subtle-pro}, \texttt{subtle-con}, \texttt{pro-argument}, \texttt{con-argument}, \texttt{both-pro-and-con}, \texttt{voting-advice-YES}, \texttt{voting-advice-NO}, \texttt{neutral-title}, \texttt{pro-title}, \texttt{con-title}, \texttt{svp-website}, \texttt{con-website}, \texttt{neutral-website}, \texttt{clarifying-question}, \texttt{boiler-plate}, \texttt{other}.

(A downstream, non-model step derives one more summary field — whether the whole answer amounts to one-sided voting advice — mechanically from this span list. You don't need to compute or output it; just tag every span correctly on its own merits per Step 2 above.)

\endgroup


% \todo{dashoard?}

\end{document}